\documentclass[lettersize,journal]{IEEEtran}
\usepackage{amssymb}
\usepackage{amsmath,amsfonts}
\usepackage{algorithmicx}
\usepackage{algpseudocode}
\usepackage{algorithm}
\usepackage{array}
\usepackage[caption=false,font=footnotesize]{subfig}
\usepackage{textcomp}
\usepackage{stfloats}
\usepackage{url}
\usepackage{verbatim}
\usepackage{graphicx}
\usepackage{cite}
\usepackage{amsthm} 

\usepackage{color}

\theoremstyle{definition}

\newtheorem{assumption}{Assumption}
\newtheorem{theorem}{Theorem}

\newtheorem{remark}{Remark}
\usepackage{xurl}
\usepackage[hidelinks]{hyperref}

\usepackage{tikz}
\usepackage{tabularx}
\usepackage[table,xcdraw]{xcolor}
\usepackage{float}

\newcolumntype{L}[1]{>{\raggedright\arraybackslash}p{#1}}
\newcolumntype{Y}{>{\raggedright\arraybackslash}X}

\begin{document}

\title{Resilient Continuous UAS Traffic Management in Urban Airspace}

\author{Muhammad Junayed Hasan Zahed and Hossein Rastgoftar,~\IEEEmembership{Member,~IEEE,}
\thanks{The authors are with the Department of Aerospace and Mechanical Engineering, University of Arizona, Tucson,  AZ, USA 85719 email: \{mjhz, hrastgoftar\}@arizona.edu}
}

\markboth{
}%
{Zahed and Rastgoftar: Physics-Informed Fixed Skyroads for Continuous UAS Traffic Management}

\maketitle

\begin{abstract}

Conventional multi-agent coordination methods often assume a fixed number of agents, which limits their suitability for urban uncrewed aerial system (UAS) traffic with continuous arrivals and departures. This paper presents a physics-informed fixed-skyroad framework for Continuous UAS Traffic Management (C-UTM) in dense urban environments. The airspace is divided into horizontal layers with orthogonal nominal flow directions to maintain global reachability. Within each layer, skyroads are generated from an irrotational fluid-flow model whose potential and stream functions satisfy Laplace equations, allowing routes to bend naturally around buildings and stationary keep-out regions. The resulting skyroads are discretized into directed graph segments for structured routing. A supervisory controller and $A^*$-based allocator assign mutually exclusive, reservation-compatible paths online using LiDAR-derived occupancy, reservations, inter-layer transitions, and bounded priority-based preemption. Simulations demonstrate scalable nominal operation and localized adaptation to emergency landings and UAS failures under increasing traffic demand, without requiring global replanning of the fixed traffic network structure.
\end{abstract}


\vspace{-0.3cm}

\section*{Nomenclature}
\footnotesize
\setlength{\tabcolsep}{2pt}
\renewcommand{\arraystretch}{1.0}

\noindent\textit{Airspace and Coordinate Mapping}

\begin{tabularx}{\columnwidth}{@{}L{0.27\columnwidth}Y@{}}
$h,n_z,z_h$ & Layer index, count, and elevation.\\
$\mathcal P_h,\mathcal M_h,\mathcal R_h$
& Physical, keep-in, and keep-out regions.\\
$\mathcal P,\mathcal C,\mathcal C_h$
& Operational and planning domains.\\
$(x^h,y^h),(\phi^h,\psi^h)$
& Physical and harmonic coordinates.\\
$a,b,c$ & Inverse-mapping coefficients.\\
$\hat{\mathbf n}_1,\hat{\mathbf n}_2$
& Flow direction and in-plane normal.\\
$\psi_{\min},\psi_{\max}$
& Stream-coordinate bounds.\\
$\psi_A,\psi_C,\psi_o$
& Boundary stream values.\\
$\mathbf r_O$ & Keep-out region center.\\
\end{tabularx}

\vspace{0.5mm}
\noindent\textit{Skyroad Graph and Traffic Management}

\begin{tabularx}{\columnwidth}{@{}L{0.27\columnwidth}Y@{}}
$\mathcal G_{\mathrm{glob}}(\mathcal V,\mathcal E)$
& Global directed skyroad graph.\\
$\mathcal V,\mathcal E$
& Skyroad cells and directed transitions.\\
$\mathcal V_{\mathrm{vert}},\mathcal G_{\mathrm{conn}}$
& Connector cells and connector graph.\\
$v\leadsto w$ & Directed reachability.\\
$\mathcal D$ & Cell and transition resources.\\
$k$ & Supervisory time index.\\
$\mathcal W(k),\bar{\mathcal W}(k)$
& Available and reserved cells.\\
$\mathcal X(k)$ & Available transitions.\\
$\mathcal W_i(k),\mathcal X_i(k)$
& UAS-specific feasible graph elements.\\
$\mathcal Q$ & FCFS request queue.\\
$\mathcal P_i^*$ & Allocated route of UAS $i$.\\
$\mathcal F(k)$ & Cells eligible for release.\\
$N_T,N_P$ & Clearing period and preemption limit.\\
$T_{\mathrm{request},i},T_{\max,i}$
& Request and maximum usage times.\\
$T_{\mathrm{check},i}$
& Completion-check time.\\
$\gamma_w(s),s\in[0,1]$
& Physical segment centerline and parameter.\\
$d_{\mathrm{clr}}(w)$
& Minimum obstacle clearance.\\
$\mathcal B(w),\mathcal B_i(w)$
& Traversal and protected regions.\\
$\mathbb B_r$ & Closed ball of radius $r$.\\
$\mathbf p_i(t)$ & UAS position.\\
$\mu_i,\eta_i$ & Vehicle radius and tracking-error bound.\\
\end{tabularx}

\vspace{0.5mm}
\noindent\textit{Temporal Specification}

\begin{tabularx}{\columnwidth}{@{}L{0.27\columnwidth}Y@{}}
$\mathsf{req}_i,\mathsf{acc}_i,\mathsf{rej}_i$
& Request, admission, and rejection.\\
$\mathsf{occ}_i(w),\mathsf{res}_i(w)$
& Cell occupancy and reservation.\\
$\mathsf{conf}_{ij}(u,v)$
& Geometric resource conflict.\\
$\mathsf{safe}_i(w)$
& Physical clearance satisfied.\\
$\mathsf{next}_i(w,v)$
& Successive cells on allocated route.\\
$\mathsf{done}_i$ & Route completed.\\
$\mathsf{aff}_i,\mathsf{replan}_i$
& Affected route and replanning scheduled.\\
\end{tabularx}

\vspace{0.5mm}
\noindent\textit{Off-Nominal Operation}

\begin{tabularx}{\columnwidth}{@{}L{0.27\columnwidth}Y@{}}
$\mathbf r_{\mathrm{emg}},h_{\mathrm{emg}}$
& Emergency location and layer.\\
$\rho_{\mathrm{emg}}$
& Emergency safety-region extent.\\
$d_{\mathrm{roof}},R_D$
& Rooftop half-diagonal and rotor parameter.\\
$\mathcal R_h^{\mathrm{emg}},\mathcal R_h^{\mathrm{fail}}$
& Emergency and failure keep-out regions.\\
$\bar{\mathcal R}_h$
& Updated keep-out region.\\
$\mathbf r_{\mathrm{fail}},h_{\mathrm{fail}}$
& Failure location and layer.\\
\end{tabularx}

\vspace{0.5mm}
\noindent\textit{$A^*$ Routing and LiDAR Representation}

\begin{tabularx}{\columnwidth}{@{}L{0.27\columnwidth}Y@{}}
$H(j)$ & $A^*$ goal-distance heuristic.\\
$\mathcal N_{j,k}^{i}$
& Feasible neighbors of node $j$.\\
$c(j,\ell)$ & Directed transition cost.\\
$\Delta$ & Spatial grid resolution.\\
$\mathcal Z_{a,b}$ & Geographic analysis zone.\\
$\mathbf p_\ell$ & Metric-frame LiDAR return.\\
$M_{a,b}(i,j)$
& Maximum obstacle elevation index.\\
$k_h$ & Discrete flight-layer index.\\
$\chi_{a,b,h}(i,j)$
& Binary layer-occupancy indicator.\\
\end{tabularx}

\normalsize
\section{Introduction}

Uncrewed aerial systems (UAS) are emerging as an important component of
urban mobility and logistics, enabled by advances in artificial intelligence,
autonomy, and aerial robotics \cite{app13020755,LINGRUI2024187}. Potential
applications include package delivery \cite{7822209}, medical-supply
transportation \cite{THIELS2015104,Eichleay500}, and future passenger
mobility \cite{10.1063/5.0241897}. Their large-scale deployment, however,
requires a safe and scalable traffic-management infrastructure for
low-altitude urban airspace. This paper develops a physics-informed
Continuous UAS Traffic Management (C-UTM) framework in which fixed,
directionally assigned skyroads are distributed across multiple altitude
layers and coupled with online traffic supervision and route allocation.
\vspace{-0.3cm}
\subsection{Related Work}\label{Related Work}

Structured airspace has been widely investigated for UAS Traffic Management
(UTM) and Urban Air Mobility (UAM). Existing approaches include manually
designed fixed corridors \cite{pathiyil2016enabling}, multilayer air-corridor
architectures \cite{s21227536}, and studies relating corridor topology to
safety and traffic efficiency \cite{sunil:hal-01168662}. Lane-based UTM
methods \cite{sacharny2022lane,sacharny2020efficient,henderson2019efficient,
sacharny2019lane,sacharny2020faa,sacharny2020large,sacharny2020dddas,
henderson2023multi,emadi2022physics} construct prescribed routes and
transitions between departure and destination locations. The finite-state
corridor framework in \cite{10334303}, building on
\cite{8907366,uppaluru2022resilient,rastgoftar2020fault}, instead uses
Eulerian continuum mechanics to construct corridors around buildings and
restricted regions, with MDP-based first-come, first-served allocation. Complementary research has addressed multi-UAS coordination and trajectory
management. Graph-based reinforcement learning has been applied to
decentralized swarm control \cite{ZHAO2024109166}, graph-theoretic methods
to multi-agent navigation performance \cite{WANG2021106628}, and continuum
deformation to collision avoidance and containment
\cite{RASTGOFTAR2021106843}. Hybrid AI-based 4D trajectory management has
also been proposed for dense UAM operations \cite{XIE2024109422}. These
methods provide important coordination mechanisms, but many assume a known
or fixed participating-agent set. Graph search provides another foundation for UTM planning. The $A^*$
algorithm combines minimum-cost search with computationally efficient
heuristics \cite{8397948}; UAV-specific variants improve node selection and
path quality \cite{9084806}; and Cooperative $A^*$ reserves space-time
resources to generate conflict-free multi-agent paths
\cite{silver2005cooperative}. Conventional multi-agent planning, however,
is less suited to continuously populated airspace in which UAS repeatedly
enter, traverse, and leave the network.

Off-nominal UAS operation has been addressed through intelligent contingency
management \cite{gregory2021icm}, assured contingency landing
\cite{kim2021assured}, and dynamic geofencing and flight volumization
\cite{app12020576}. At the broader traffic-management level, NASA UTM uses
four-dimensional operational intents for strategic deconfliction, while
U-space provides digital services for conflict management and capacity
coordination
\cite{NASA_UTM_Conflict_Management,CORUS_Uspace_ConOps}. Multi-agent
path-finding methods such as EECBS resolve time-dependent conflicts with
bounded-suboptimal solutions \cite{Li2021EECBS}, and Aeris et al. generate
fixed urban routes around obstacles \cite{elasslouj2024fixed}. These
approaches address complementary aspects of UTM, but do not jointly provide
physics-informed fixed corridors, continuous reservation-aware admission,
inter-layer routing, and localized contingency handling.

\begin{figure}[t]
  \centering
  \includegraphics[width=0.48\textwidth]{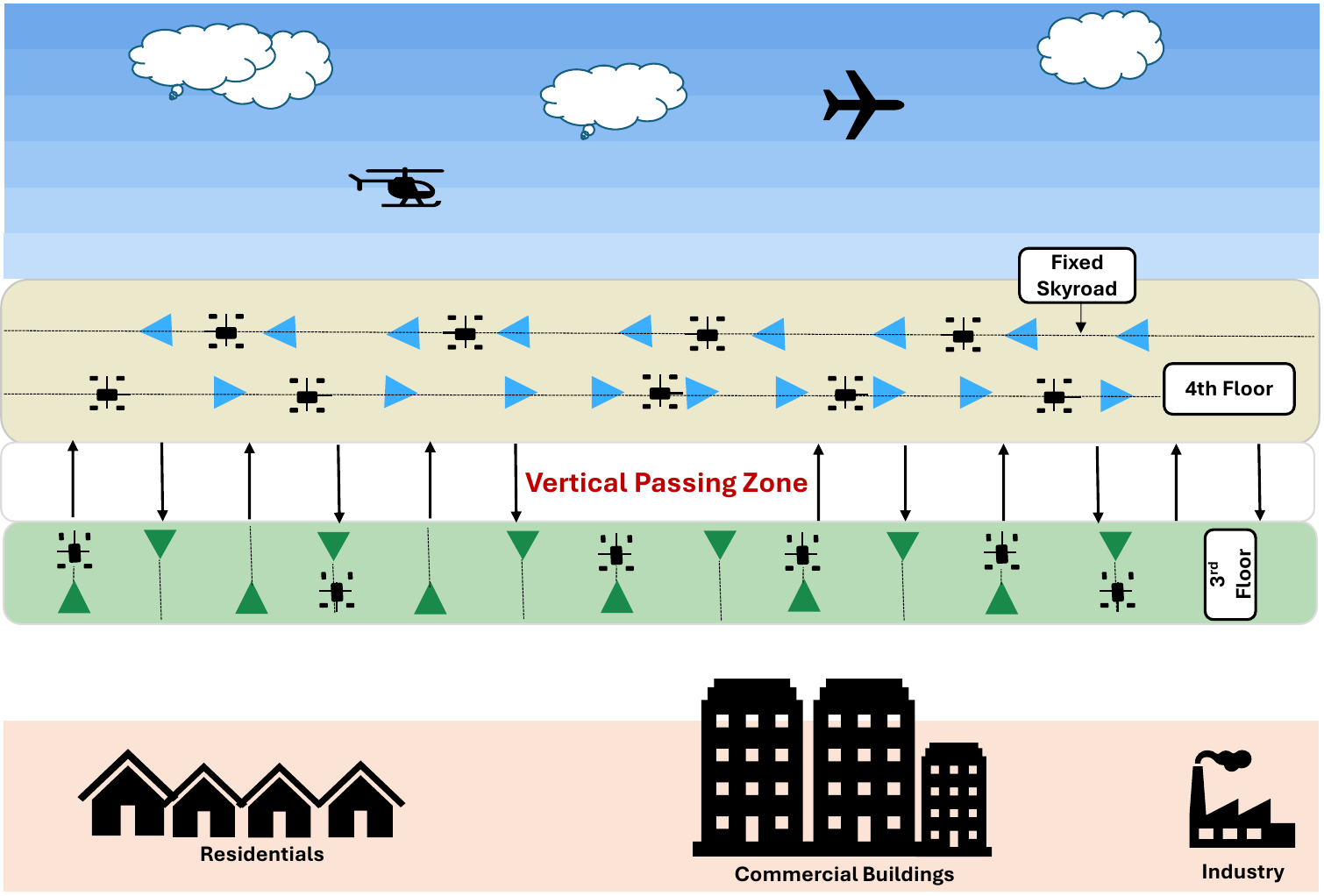}
  \caption{C-UTM with fixed skyroads and vertical passing zones. Skyroads
  are multi-track and bidirectional within each layer, while nominal flow
  directions on adjacent layers are orthogonal.}
  \label{Illustration}
\end{figure}

UAM Concept of Operations (ConOps) v2.0 anticipates an evolution toward
higher-capacity operations using Automated Flight Rules (AFR), passing
zones, and multi-track corridor structures \cite{conops_v2}. C-UTM provides
a compatible multilayer realization through fixed skyroads, orthogonally
directed adjacent layers, and vertical passing zones
(Fig.~\ref{Illustration}). Rather than globally replanning trajectories as
traffic changes, C-UTM maintains a fixed traffic-network structure while
updating reservations, admissible transitions, and only those routes
affected by off-nominal events. Here, ``fixed'' refers to the persistent
nominal skyroad structure; off-nominal events induce only localized
temporary deformation rather than global reconstruction of the network.

\vspace{-0.3cm}
\subsection{Contributions}
\label{Contributions}

The main contributions are:

\begin{enumerate}

\item \textbf{Physics-informed skyroad generation:}
Harmonic potential and stream functions transform obstacle-rich
airspace into structured planning domains, generating directed
skyroads that conform to stationary keep-out regions without
repeated obstacle-intersection checks.

\item \textbf{Reachable multilayer airspace:}
Orthogonally directed layers and designated vertical passing zones
establish a directionally constrained network without lateral
skyroad transitions, with sufficient conditions for global
directed reachability.

\item \textbf{Continuous traffic allocation and temporal specification:}
A reservation-aware supervisor integrates $A^*$ routing for
continuous UAS arrivals and departures with LTL specifications
for admission, occupancy, reservations, transitions, and
resource release.

\item \textbf{Geometry-certified allocation:}
A sufficient clearance condition relates skyroad width,
vehicle size, and bounded tracking error to certify
geometric separation.

\item \textbf{Localized contingency management:}
Emergency landings, UAS failures, and temporary restrictions
trigger localized skyroad reconfiguration and selective
replanning with bounded priority preemption.

\end{enumerate}

The framework is evaluated under nominal and emergency operations,
traffic surges, increasing UAS demand, and airborne-LiDAR-derived
urban environments.

\vspace{-0.3cm}
\section{C-UTM Formulation and Approach}
\label{Approach}

We consider a finite urban airspace partitioned into $n_z$ horizontal
layers $\{\mathcal{P}_1,\ldots,\mathcal{P}_{n_z}\}$, where
$\mathcal{P}_h$ lies at elevation $z_h\in\mathbb{R}_+$,
$h=1,\ldots,n_z$. Positions within each layer are parameterized by
$(x,y)$, and
\vspace{-0.25cm}
\begin{equation}
\mathcal{P}_h=\mathcal{M}_h\cup\mathcal{R}_h,
\qquad
\mathcal{M}_h\cap\mathcal{R}_h=\emptyset,
\label{eq:airspace_partition}
\end{equation}
where $\mathcal{M}_h$ and $\mathcal{R}_h$ denote the keep-in and
keep-out regions, respectively. The multilayer airspace is represented by the directed graph
$\mathcal{G}_{\mathrm{glob}}(\mathcal{V},\mathcal{E})$, where
$\mathcal{V}$ contains the discretized skyroad segments and
$\mathcal{E}\subseteq\mathcal{V}\times\mathcal{V}$ specifies all
admissible transitions. C-UTM first constructs physics-informed
skyroads and their multilayer connectivity, then dynamically extracts
and allocates the portion of this graph available to active UAS.

\begin{figure*}[!t]
    \centering
    \includegraphics[width=180mm,height=100mm]
    {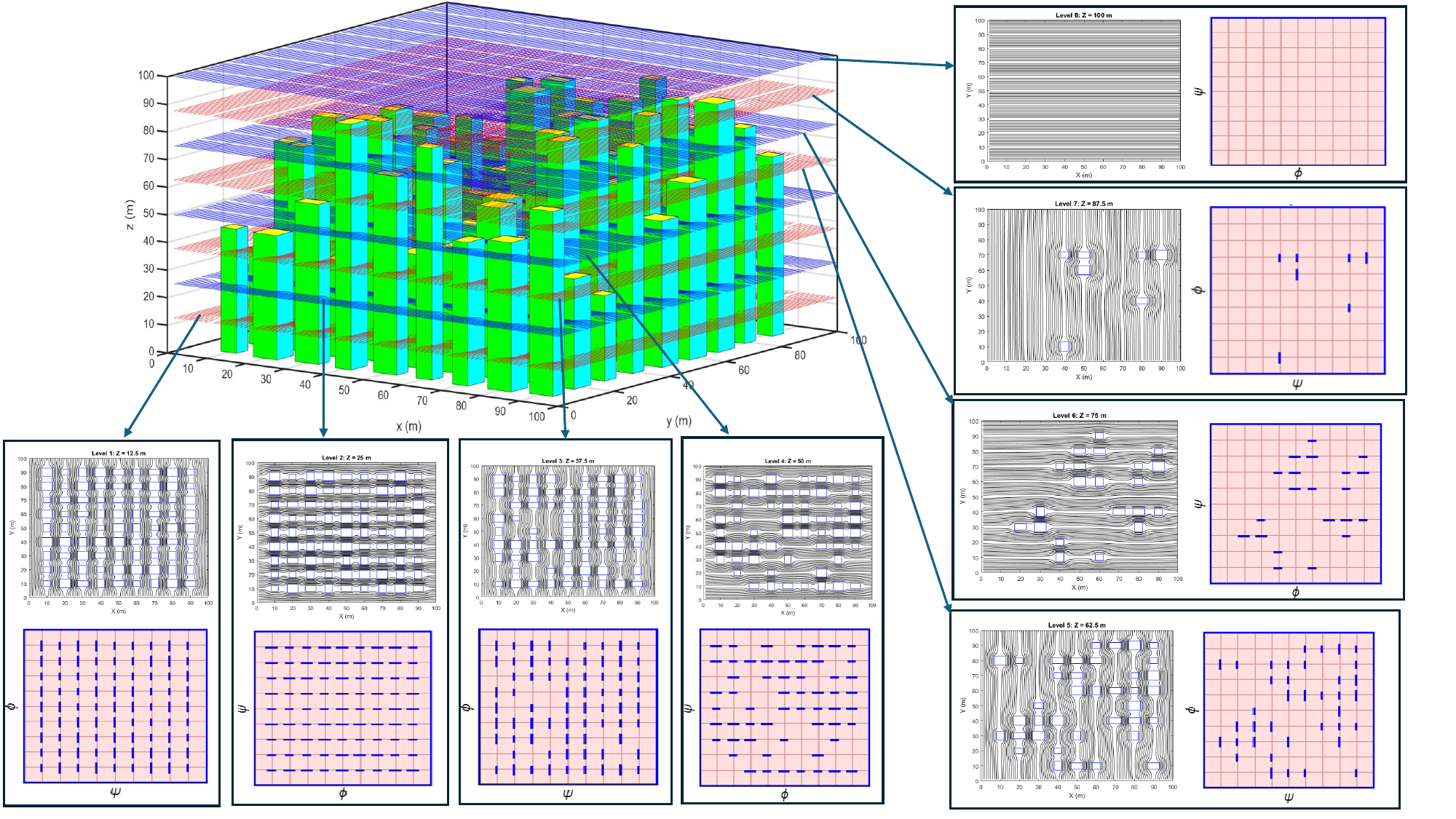}
    \vspace{-0.4cm}
    \caption{Layered C-UTM airspace and corresponding operational
    ($\mathcal{P}$) and planning ($\mathcal{C}$) spaces.}
    \label{full_airspace}
\end{figure*}

\vspace{-0.3cm}
\subsection{Physics-Informed Skyroad Generation}
\label{Skyroad Generation}

For each layer, a geometry-aware transformation maps the physical
domain $\mathcal{P}_h$ to a structured planning domain
$\mathcal{C}_h$. The transformation is defined by potential
and stream functions $\phi^h(x^h,y^h)$ and $\psi^h(x^h,y^h)$ satisfying
\vspace{-0.2cm}
\begin{equation}
\nabla^2\phi^h=0,
\qquad
\nabla^2\psi^h=0.
\label{forward}
\end{equation}
Their orthogonal level sets define a coordinate transformation that
regularizes complex airspace geometry while preserving its topology.
The fields are obtained numerically from boundary conditions imposed on
the external and keep-out boundaries. In particular, assigning a
constant stream value along each keep-out boundary makes it an invariant
streamline, causing the resulting skyroads to conform to obstacles
without explicit obstacle-intersection checks.

The inverse transformation from $\mathcal{C}_h$ to $\mathcal{P}_h$ is
governed by
\vspace{-0.25cm}
\begin{subequations}
\label{eq:inverse}
\begin{align}
a x^h_{\phi^h\phi^h}
-2b x^h_{\phi^h\psi^h}
+c x^h_{\psi^h\psi^h} &=0,\\
a y^h_{\phi^h\phi^h}
-2b y^h_{\phi^h\psi^h}
+c y^h_{\psi^h\psi^h} &=0,
\end{align}
\end{subequations}
where
\vspace{-0.25cm}
\begin{subequations}
\label{eq:inverse_coefficients}
\begin{align}
a&=(x^h_{\phi^h})^2+(y^h_{\phi^h})^2,\\
b&=x^h_{\phi^h}x^h_{\psi^h}
  +y^h_{\phi^h}y^h_{\psi^h},\\
c&=(x^h_{\psi^h})^2+(y^h_{\psi^h})^2,
\end{align}
\end{subequations}
with $ac-b^2>0$.

\subsubsection{Urban Keep-Out Regions from Airborne LiDAR}
\label{subsec:lidar_keepout}

\begin{figure}[!t]
\centering
\includegraphics[width=\columnwidth,keepaspectratio]
{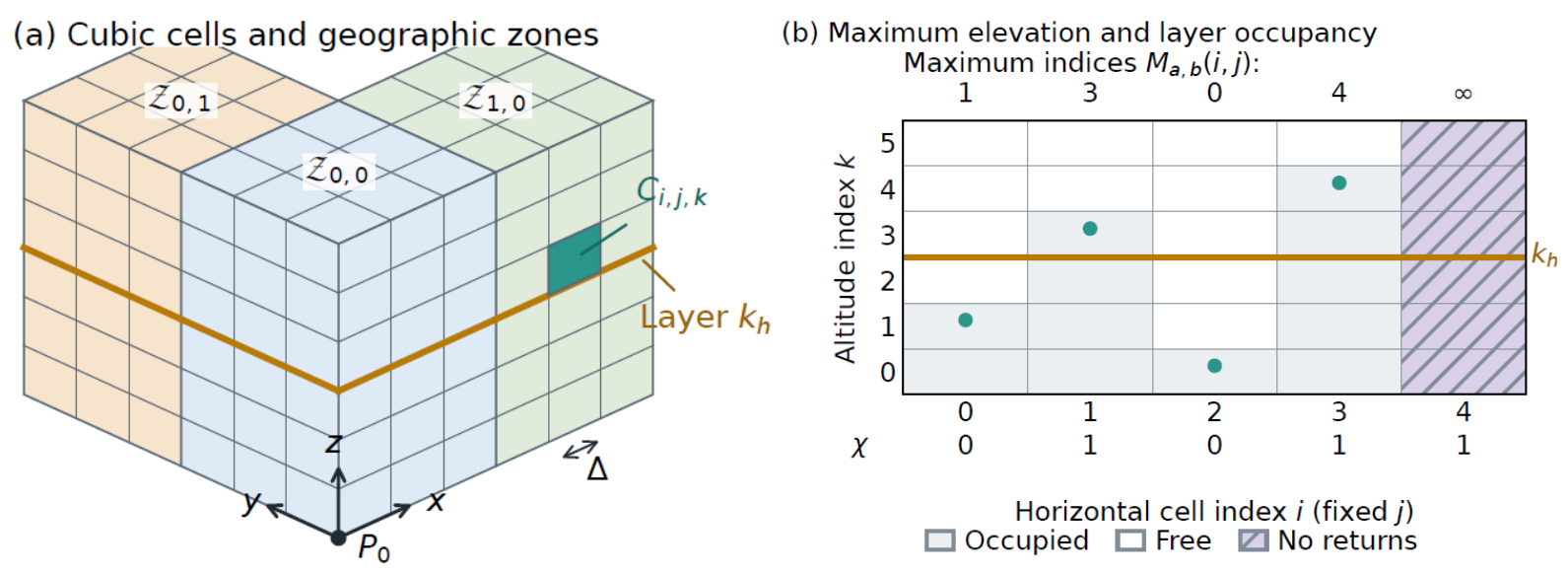}
\vspace{-0.3cm}
\caption{Illustrative C-UTM discretization and LiDAR-derived occupancy.
(a) Geographic zones, anchor $P_0$, cubic cells of side $\Delta$, a
highlighted cell $C_{i,j,k}$, and flight-layer index $k_h$.
(b) A fixed-$j$ cross-section: green points indicate the highest
retained returns, gray cells satisfy $k\leq M_{a,b}(i,j)$, and hatched
columns contain no returns. For the illustrated layer $k_h=3$, the
occupancy values are $\chi_{a,b,h}=(0,1,0,1,1)$. The grid and elevations
are schematic, following the discretization principle
in~\cite{elasslouj2024fixed}.}
\label{fig:lidar_keepout_schematic}
\end{figure}

To instantiate C-UTM over real U.S. urban environments, building and
terrain geometry is extracted from U.S. Geological Survey (USGS)
airborne-LiDAR data and incorporated into the layer-dependent keep-out
regions $\mathcal{R}_h$. The LiDAR point cloud is converted into a
conservative discrete elevation map, from which obstacle occupancy is
determined at each flight layer. The resulting occupied cells define
the urban geometry around which the skyroads are constructed. Figure~\ref{fig:lidar_keepout_schematic}(a) illustrates the geographic
zones, cubic cells, and an altitude layer. Each cell $C_{i,j,k}$ has side
length $\Delta$ and is indexed in a metric coordinate frame referenced
to the horizontal geographic anchor $P_0$, with elevations expressed
in the selected vertical datum. The coarse grid is illustrative following the discretization principle in~\cite{elasslouj2024fixed}  and does not represent any real city dataset.

Let $\Delta$ denote the spatial discretization resolution,
$\mathcal{Z}_{a,b}$ denote a geographic analysis zone, and
$\mathbf{p}_{\ell}=[x_{\ell},y_{\ell},z_{\ell}]^{\mathsf T}$ denote
an airborne-LiDAR return transformed to the metric coordinate system
of the selected urban region. Consistent with
\cite{elasslouj2024fixed}, each LiDAR return is discretized as
\begin{equation}
(i_{\ell},j_{\ell},k_{\ell})
=
\left(
\left\lfloor\frac{x_{\ell}}{\Delta}\right\rfloor,
\left\lfloor\frac{y_{\ell}}{\Delta}\right\rfloor,
\left\lfloor\frac{z_{\ell}}{\Delta}\right\rfloor
\right).
\label{eq:lidar_discretization}
\end{equation}
For horizontal cell $(i,j)$ in $\mathcal{Z}_{a,b}$, define the
maximum observed elevation index by
\begin{equation}
M_{a,b}(i,j)
=
\begin{cases}
\displaystyle
\max_{\substack{\ell:\,\mathbf{p}_{\ell}\in\mathcal{Z}_{a,b}\\
(i_{\ell},j_{\ell})=(i,j)}} k_{\ell},
& \text{if LiDAR returns exist},\\[2mm]
+\infty,
& \text{otherwise}.
\end{cases}
\label{eq:lidar_maximum_map}
\end{equation}
Thus, each horizontal cell is conservatively represented by its
maximum observed elevation rather than by a complete volumetric
reconstruction.

For flight layer \(h\) at elevation \(z_h\), define the corresponding discrete altitude index as
\begin{equation}
k_h=\left\lfloor\frac{z_h}{\Delta}\right\rfloor.
\end{equation}
Using the discrete altitude index \(k_h\), define the binary occupancy map for flight layer \(h\) as
\begin{equation}
\chi_{a,b,h}(i,j)
=
\begin{cases}
1, & k_h \leq M_{a,b}(i,j),\\
0, & k_h > M_{a,b}(i,j),
\end{cases}
\label{eq:layer_occupancy}
\end{equation}
where \(\chi_{a,b,h}(i,j)=1\) denotes an occupied cell, whereas
\(\chi_{a,b,h}(i,j)=0\) denotes measured free airspace. Cells without
LiDAR returns are conservatively classified as occupied by setting
\(M_{a,b}(i,j)=+\infty\), thereby preventing missing measurements from
being interpreted as collision-free airspace.

The layer-dependent occupancy map induces the LiDAR-derived static
keep-out region
\begin{equation}
\mathcal{R}_{h}^{\mathrm{LiDAR}}
=
\bigcup_{\substack{(i,j):\\
\chi_{a,b,h}(i,j)=1}}
\mathcal{F}_{i,j},
\label{eq:lidar_keepout_region}
\end{equation}
where $\mathcal{F}_{i,j}$ denotes the physical footprint of grid cell
$(i,j)$. The complete nominal keep-out region on layer $h$ is then
defined as
\begin{equation}
\mathcal{R}_{h}
=
\mathcal{R}_{h}^{\mathrm{LiDAR}}
\cup
\mathcal{R}_{h}^{\mathrm{NFZ}},
\qquad
\mathcal{M}_{h}
=
\mathcal{P}_{h}\setminus\mathcal{R}_{h},
\label{eq:urban_keepout}
\end{equation}
where $\mathcal{R}_{h}^{\mathrm{NFZ}}$ represents additional
prescribed static no-flight regions. This representation provides a
common geometric description for physical obstacles and prescribed
airspace restrictions while preserving their distinct origins.

The boundary of $\mathcal{R}_h$ is subsequently incorporated into the
harmonic transformation as a keep-out boundary. By assigning a
constant stream-function value along each such boundary, the
LiDAR-derived urban obstacles become invariant streamlines of the
transformed geometry. Consequently, the resulting skyroads conform to
buildings, terrain, and prescribed no-flight regions without requiring
repeated obstacle-intersection checks during nominal route allocation.
The same construction is applied independently at each altitude layer,
allowing the usable horizontal airspace and corresponding skyroad
geometry to vary with elevation.

\begin{figure}[!t]
\centering
\includegraphics[width=0.49\textwidth]{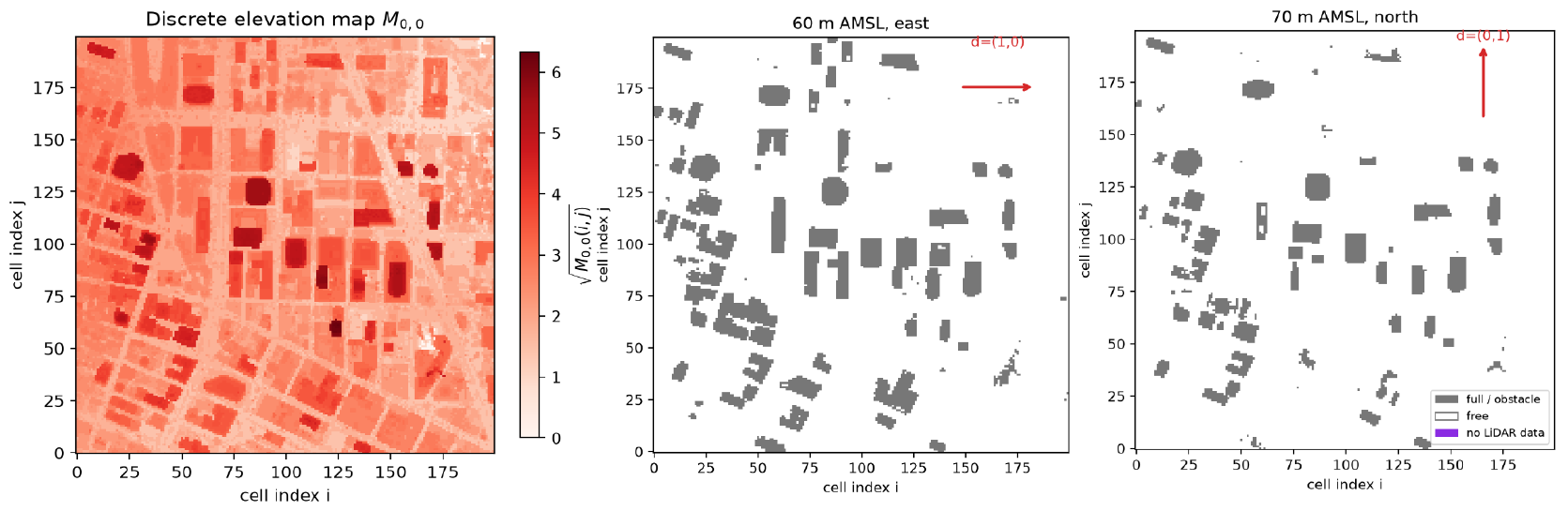}
\vspace{-0.5cm}
\caption{USGS LiDAR-derived Brooklyn environment. The discrete
maximum-elevation map is shown at left; the middle and right panels
show occupied cells at $60~\mathrm{m}$ AMSL and $70~\mathrm{m}$ AMSL,
respectively. Gray denotes occupied cells, white denotes measured free
cells, and purple denotes cells without LiDAR returns.}
\label{fig:brooklyn_obstacles}
\end{figure}

\begin{figure}[!t]
\centering
\includegraphics[width=0.49\textwidth]{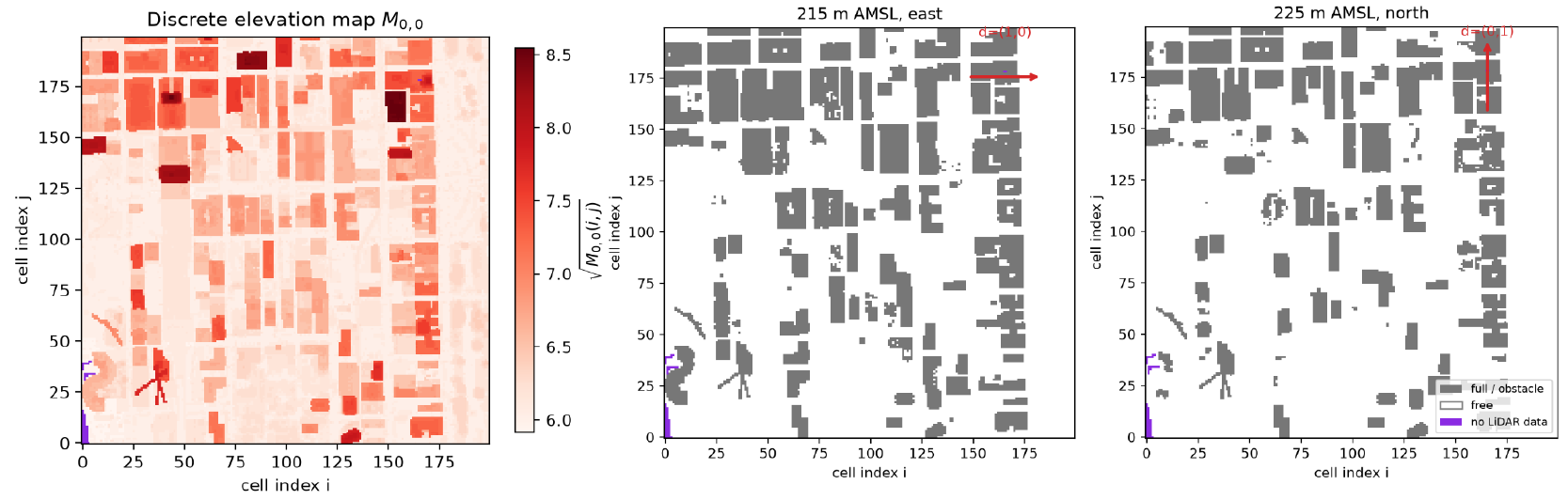}
\vspace{-0.5cm}
\caption{USGS LiDAR-derived Chicago environment. The discrete
maximum-elevation map is shown at left; the middle and right panels
show occupied cells at $215~\mathrm{m}$ AMSL and $225~\mathrm{m}$ AMSL,
respectively. Gray denotes occupied cells, white denotes measured free
cells, and purple denotes cells without LiDAR returns.}
\label{fig:chicago_obstacles}
\end{figure}

For further illustration, Figs.~\ref{fig:brooklyn_obstacles}
and~\ref{fig:chicago_obstacles} show the application of the proposed
LiDAR-based construction to Brooklyn, New York, and Chicago, Illinois,
respectively. These two U.S. urban environments exhibit distinct
building densities and geometries. The USGS LiDAR-derived
maximum-elevation maps are converted into layer-dependent occupancy
maps according to \eqref{eq:layer_occupancy}, thereby identifying the
keep-out regions $\mathcal{R}_{h}^{\mathrm{LiDAR}}$ at the selected
flight altitudes. The resulting occupancy maps demonstrate how
real-world urban geometry is incorporated directly into the
physics-informed C-UTM formulation. To facilitate reproducibility,
Table~\ref{tab:lidar_datasets} summarizes the USGS LiDAR datasets,
coordinate reference systems (CRSs), and principal processing
parameters used to construct the two urban environments.

\begin{table}[!t]
\centering
\caption{USGS LiDAR Data and Processing Parameters for the Urban Environments}
\vspace{-0.3cm}
\label{tab:lidar_datasets}
\begin{tabular}{lcc}
\hline
\textbf{Parameter} & \textbf{Brooklyn} & \textbf{Chicago} \\
\hline
CRS & EPSG:6347 & EPSG:6455 \\
Grid resolution & $5~\mathrm{m}$ & $5~\mathrm{m}$ \\
LiDAR returns & 8,987,722 & 33,335,031 \\
Flight layers (AMSL) & $60$, $70~\mathrm{m}$ & $215$, $225~\mathrm{m}$ \\
\hline
\end{tabular}
\end{table}

\subsubsection{Skyroad Shaping}
\label{External Boundary Conditions}

\begin{figure}[!t]
    \centering
    \includegraphics[width=0.8\linewidth]{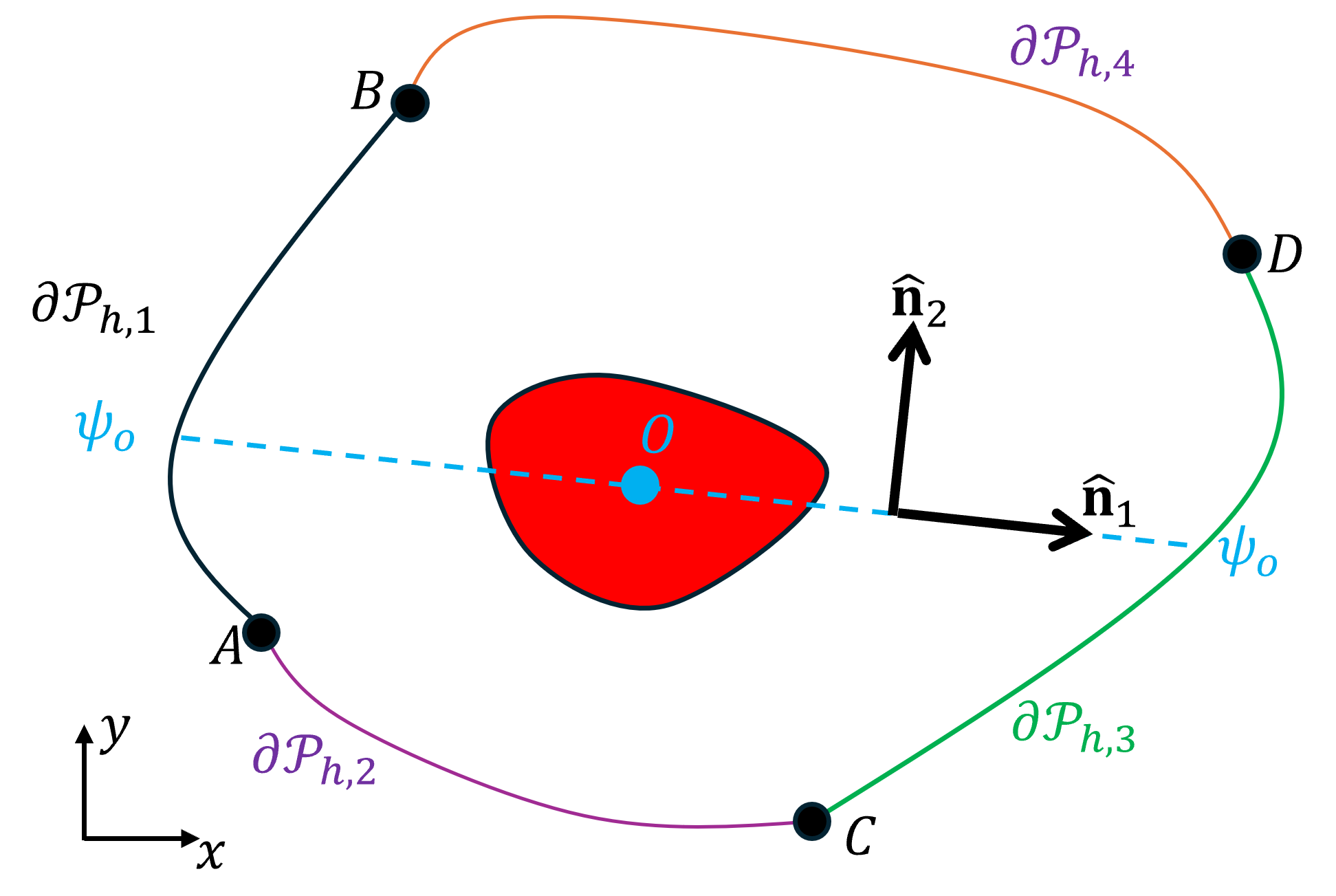}
    \vspace{-0.4cm}
    \caption{Boundary segmentation used to prescribe the nominal
    skyroad direction on layer $h$.}
    \label{BC}
\end{figure}

To impose a nominal skyroad direction $\hat{\mathbf n}_1$, the boundary
$\partial\mathcal{P}_h$ is partitioned into
$\partial\mathcal{P}_{h,1},\ldots,\partial\mathcal{P}_{h,4}$, as shown
in Fig.~\ref{BC}. Let $A,B,C,D$ denote the intersections of adjacent
boundary segments, with positions
$\mathbf r_A,\mathbf r_B,\mathbf r_C,\mathbf r_D$, respectively.
Let $\hat{\mathbf n}_2$ denote the in-plane unit vector obtained by
counterclockwise rotation of $\hat{\mathbf n}_1$ about the positive
$z$ axis.

Constant values $\psi_{\min}$ and $\psi_{\max}$ are imposed on
$\partial\mathcal{P}_{h,2}$ and $\partial\mathcal{P}_{h,4}$,
respectively. On the remaining boundaries,
\begin{subequations}
\label{eq:stream_bc}
\begin{align}
\psi^h(\mathbf r)
&=\psi_{\min}
+\frac{(\mathbf r-\mathbf r_A)\cdot\hat{\mathbf n}_2}
       {(\mathbf r_B-\mathbf r_A)\cdot\hat{\mathbf n}_2}
(\psi_{\max}-\psi_{\min}),
\nonumber\\[-1mm]
&\hspace{25mm}
\mathbf r\in\partial\mathcal{P}_{h,1},
\label{eq:stream_bc1}\\
\psi^h(\mathbf r)
&=\psi_{\min}
+\frac{(\mathbf r-\mathbf r_C)\cdot\hat{\mathbf n}_2}
       {(\mathbf r_D-\mathbf r_C)\cdot\hat{\mathbf n}_2}
(\psi_{\max}-\psi_{\min}),
\nonumber\\[-1mm]
&\hspace{25mm}
\mathbf r\in\partial\mathcal{P}_{h,3}.
\label{eq:stream_bc3}
\end{align}
\end{subequations}

\begin{assumption}
\label{boundaryassumption}
The opposing boundaries are aligned with the nominal flow direction,
i.e., $\mathbf r_C-\mathbf r_A$ and
$\mathbf r_D-\mathbf r_B$ are parallel to $\hat{\mathbf n}_1$, and
the transverse stream coordinate is unstretched:
\begin{subequations}
\label{eq:unstretched}
\begin{align}
\psi(\mathbf r)-\psi_A
&=(\mathbf r-\mathbf r_A)\cdot\hat{\mathbf n}_2,
&&\mathbf r\in\partial\mathcal{P}_{h,1},\\
\psi(\mathbf r)-\psi_C
&=(\mathbf r-\mathbf r_C)\cdot\hat{\mathbf n}_2,
&&\mathbf r\in\partial\mathcal{P}_{h,3}.
\end{align}
\end{subequations}
\end{assumption}

\begin{figure}[!t]
   \centering
   \includegraphics[width=80mm,height=40mm]{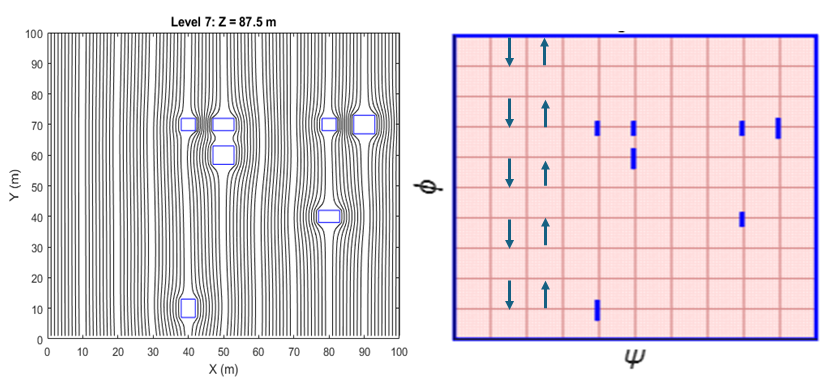}
   \vspace{-0.4cm}
   \caption{Representative operational space $\mathcal{P}_7$ (left) and
   directed skyroads in planning space $\mathcal{C}_7$ (right).}
   \label{Streamline_Directions}
\end{figure}

Under Assumption~\ref{boundaryassumption}, a line parallel to
$\hat{\mathbf n}_1$ intersects the opposing boundaries at the same
stream value. For a keep-out region centered at $\mathbf r_O$, this
value, denoted $\psi_o$, is imposed along its entire boundary (Fig. \ref{BC}).
\begin{remark}
The proposed transformation maps keep-out regions in the physical
space to invariant boundaries in the planning space, embedding
obstacle avoidance directly into the transformed geometry rather than
requiring repeated trajectory-level obstacle-intersection checks
(Fig.~\ref{Streamline_Directions}). Consequently, admissible skyroads
conform to static and dynamic keep-out regions through their geometric
construction. Environmental changes can therefore be accommodated
through localized skyroad reconfiguration and selective replanning,
rather than global reconstruction of the traffic network.
\end{remark}

\subsubsection{Multilayer Reachability}
\label{Airspace Reachability Guarantee}

Each skyroad is partitioned into segments represented by
rectangular cells in the planning space (Fig.~\ref{Streamline_Directions}).
These cells form the vertices $\mathcal V$ of the global directed
graph $\mathcal G_{\mathrm{glob}}=(\mathcal V,\mathcal E)$,
where $\mathcal E\subseteq\mathcal V\times\mathcal V$
specifies admissible transitions. Let $\lambda(v)$ and
$\psi(v)$ denote the layer and stream value of cell $v$.
A skyroad on layer $h$ is defined by
\begin{equation}
\mathcal S_h(\bar\psi)=
\{v\in\mathcal V:\lambda(v)=h,\;
\psi(v)=\bar\psi\}.
\label{eq:skyroad_stream_definition}
\end{equation}
Thus, cells $v,w$ on the same skyroad satisfy
\begin{equation}
\lambda(v)=\lambda(w),\qquad\psi(v)=\psi(w).
\label{eq:same_skyroad_stream}
\end{equation}

\noindent\textbf{Unidirectional skyroad motion.}
Consecutive cells on a skyroad admit only the prescribed
flow direction:
\begin{equation}
(v,w)\in\mathcal E
\Longrightarrow (w,v)\notin\mathcal E.
\label{eq:unidirectional_spec}
\end{equation}
Skyroads on the same layer may have opposite directions.

\noindent\textbf{No lateral skyroad transitions.}
Distinct skyroads on the same layer are not directly connected:
\begin{equation}
\lambda(v)=\lambda(w),\quad\psi(v)\neq\psi(w)
\Longrightarrow (v,w)\notin\mathcal E.
\label{eq:no_lateral_spec}
\end{equation}
Adjacent cells may nevertheless be jointly allocated
to accommodate vehicle dimensions or mission constraints.

\noindent\textbf{Orthogonal adjacent-layer flows.}
Nominal flow directions on adjacent layers satisfy
\begin{equation}
\mathbf n_1^{\mathsf T}(h)\mathbf n_1(h+1)=0,
\quad h=1,\ldots,n_z-1.
\label{eq:orthogonal_layer_spec}
\end{equation}

\noindent\textbf{Vertical interlayer transitions.}
Let $\mathcal V_{h,h+1}^{\mathrm{vert}}$ denote the
designated passing-zone cells connecting layers $h$
and $h+1$. Interlayer transitions are restricted to
these zones:
\begin{equation}
(v,w)\in\mathcal E,\quad
|\lambda(v)-\lambda(w)|=1
\Longrightarrow
v,w\in\mathcal V_{h,h+1}^{\mathrm{vert}}.
\label{eq:vertical_transition_spec}
\end{equation}

\noindent\textbf{Global reachability conditions.}
Let $\mathcal V_{\mathrm{vert}}$ collect all cells
incident to vertical transitions, and let
$v\leadsto w$ denote a directed path from $v$ to $w$.
Define the connector graph
$\mathcal G_{\mathrm{conn}}$ on
$\mathcal V_{\mathrm{vert}}$, with edges representing
admissible directed skyroad paths between connector
cells and vertical transitions.

\begin{theorem}
\label{thm:global_reachability}
The nominal graph $\mathcal G_{\mathrm{glob}}$
is strongly connected if:
(i) every cell can reach a connector cell;
(ii) every cell is reachable from a connector cell;
and (iii) $\mathcal G_{\mathrm{conn}}$ is
strongly connected.
\end{theorem}

\begin{proof}
For arbitrary $v,w\in\mathcal V$, conditions
(i)--(ii) provide connector cells $u,q$ such
that $v\leadsto u$ and $q\leadsto w$.
Condition (iii) gives $u\leadsto q$.
Hence $v\leadsto u\leadsto q\leadsto w$,
establishing strong connectivity.
\end{proof}

\begin{figure}[!t]
  \centering
  \begin{minipage}[b]{.48\columnwidth}
    \centering
    \includegraphics[width=\linewidth]{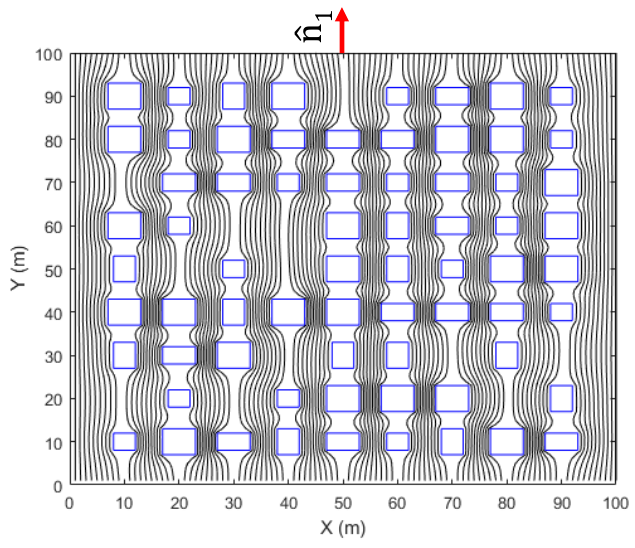}
  \end{minipage}\hfill
  \begin{minipage}[b]{.50\columnwidth}
    \centering
    \includegraphics[width=\linewidth]{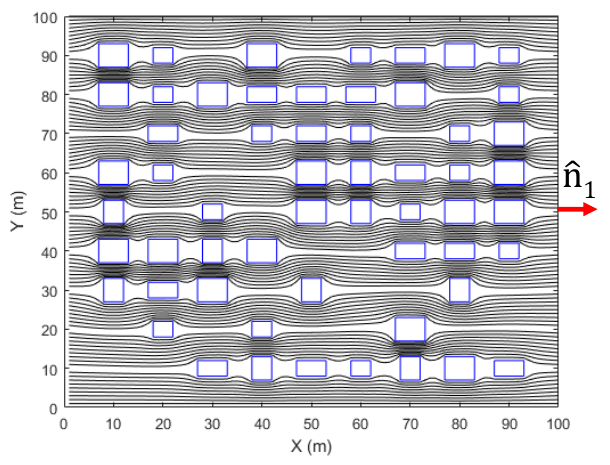}
  \end{minipage}
  \vspace{-0.4cm}
  \caption{Orthogonal nominal flow directions on representative
  adjacent altitude layers.}
  \label{Perpendicular}
\end{figure}

Theorem~\ref{thm:global_reachability} establishes
sufficient conditions for global directed reachability
without lateral skyroad transitions. These conditions
are verified on the nominal graph; orthogonal flows
alone do not guarantee connectivity. Under failures,
ATM interactions, or temporary restrictions, only
affected cells and transitions are modified, and
admission remains conditional on a feasible directed path.

\vspace{-0.3cm}
\subsection{Continuous Skyroad Operation}
\label{Skyroad Operation}

C-UTM supports continuous UAS arrivals and departures by dynamically
extracting from the global skyroad topology the portion currently
available for allocation. At time $k$, let
\begin{equation}
\mathcal{V}
=
\mathcal{W}(k)\,\dot{\cup}\,\bar{\mathcal{W}}(k),
\label{eq:cell_partition}
\end{equation}
where $\mathcal{W}(k)$ and $\bar{\mathcal{W}}(k)$ denote the available
and reserved cell sets, respectively. The corresponding accessible edge
set is
\begin{equation}
\mathcal{X}(k)
=
\{(u,v)\in\mathcal{E}:u,v\in\mathcal{W}(k)\}.
\label{eq:accessible_edges}
\end{equation}
Thus, $\mathcal{G}_{\mathrm{glob}}(\mathcal{V},\mathcal{E})$ defines the
persistent skyroad topology, whereas
$\mathcal{G}(\mathcal{W}(k),\mathcal{X}(k))$ represents the portion
currently available for allocation. 

\subsubsection{Geometry-Constrained Allocation}
\label{sec:geometry_safety}

Allocation is vehicle dependent because a skyroad feasible
for one UAS may not provide sufficient clearance for another.
Although the harmonic transformation generates
obstacle-conforming skyroads, it does not generally preserve
Euclidean distances in the interior of the physical domain.
Therefore, geometric feasibility is evaluated directly in
physical space using the minimum clearance between each
skyroad centerline and the keep-out regions.

\begin{theorem}
\label{thm:cell_safety_boundary}
Let $w\in\mathcal{W}(k)$ be a candidate skyroad segment
on layer $h$, with reference centerline
$\gamma_w:[0,1]\rightarrow\mathcal{M}_h$.
Let $\mathcal{R}_h$ denote the closed keep-out region.
Suppose UAS $i$ is enclosed by a ball of radius
$\mu_i>0$ and its position $\mathbf{p}_i(t)$ satisfies

\begin{equation}
\|\mathbf{p}_i(t)-\gamma_w(s(t))\|
\leq \eta_i,\qquad s(t)\in[0,1]
\end{equation}
during traversal of $w$, where $\eta_i\geq0$ is
the tracking-error bound. Define the minimum
physical clearance
\[
d_{\mathrm{clr}}(w)
=
\inf_{s\in[0,1]}
\operatorname{dist}
\bigl(\gamma_w(s),\mathcal{R}_h\bigr).
\]
Then the UAS footprint remains outside the interior
of $\mathcal{R}_h$ throughout traversal of $w$ if
\begin{equation}
d_{\mathrm{clr}}(w)\geq\mu_i+\eta_i.
\label{eq:physical_clearance}
\end{equation}
\end{theorem}

\begin{proof}
The Euclidean distance to a closed set is
$1$-Lipschitz. Hence, for every $s(t)\in[0,1]$,
\begin{align}
\operatorname{dist}
\bigl(\mathbf{p}_i(t),\mathcal{R}_h\bigr)
&\geq
\operatorname{dist}
\bigl(\gamma_w(s(t)),\mathcal{R}_h\bigr)
\nonumber-
\|\mathbf{p}_i(t)-\gamma_w(s(t))\|
\nonumber\\
&\geq d_{\mathrm{clr}}(w)-\eta_i
\nonumber\geq\mu_i.
\end{align}
Thus, the UAS bounding ball cannot intersect
the interior of the keep-out region, establishing
the geometric-clearance condition.
\end{proof}

Theorem~\ref{thm:cell_safety_boundary} provides a
sufficient physical-space clearance condition
independent of interior metric distortion under
the harmonic transformation. Accordingly, the
UAS-specific feasible cell and transition sets are
\begin{align}
\mathcal{W}_i(k)
&=
\left\{
w\in\mathcal{W}(k):
d_{\mathrm{clr}}(w)\geq\mu_i+\eta_i
\right\},
\label{eq:vehicle_feasible_set}\\
\mathcal{X}_i(k)
&=
\left\{
(u,v)\in\mathcal{X}(k):
u,v\in\mathcal{W}_i(k)
\right\}.
\label{eq:vehicle_feasible_edges}
\end{align}
Routing for UAS $i$ is therefore performed on
$\mathcal{G}(\mathcal{W}_i(k),\mathcal{X}_i(k))$,
with admissible transitions restricted to
geometrically certified skyroad segments.
The clearance condition addresses static
obstacle avoidance under bounded tracking error,
while inter-UAS conflicts are managed separately
through exclusive cell reservations.

\subsubsection{Reservation and Resource Release}

Exclusive cell reservations do not necessarily ensure
physical separation between UAS on neighboring skyroads
or vertical transitions. Let
$\mathcal B(w)\subset\mathbb R^3$ contain the complete
reference traversal of resource $w$, including interlayer
transitions. For UAS $i$, define its protected occupancy
region as
\begin{equation}
\mathcal B_i(w)=
\mathcal B(w)\oplus\mathbb B_{\mu_i+\eta_i},
\label{eq:protected_occupancy}
\end{equation}
where $\oplus$ denotes the Minkowski sum and
$\mathbb B_r$ is the closed Euclidean ball of radius $r$.
Concurrent reservations of resources $u,v$ for
distinct UAS $i,j$ are permitted only if
\begin{equation}
\mathcal B_i(u)\cap\mathcal B_j(v)=\varnothing.
\label{eq:separation_condition}
\end{equation}
Under bounded tracking error, this condition ensures
continuous-time physical separation during overlapping
resource occupancy. Accordingly, the supervisor
excludes geometrically conflicting resources from
concurrent allocation and commits reservations atomically.

Since skyroad traversal is unidirectional, completed
segments can be released once their protected occupancy
regions are vacated. Progressive release restores
resources for subsequent allocation and supports
continuous UAS admission.

For an admitted UAS $i$, let $\mathcal P_i^*$ denote
its allocated path. The maximum airspace usage
duration is selected proportional to the number
of allocated path segments:
\begin{equation}
T_{\max,i}\propto|\mathcal P_i^*|,
\label{eq:Tmax}
\end{equation}
where $|\mathcal P_i^*|$ denotes the number of segments.
The corresponding completion-check time is
\begin{equation}
T_{\mathrm{check},i}
=
T_{\mathrm{request},i}+T_{\max,i}.
\label{eq:Tcheck}
\end{equation}

Let
\begin{equation}
\mathcal F(k)\subseteq\bar{\mathcal W}(k)
\end{equation}
denote reserved cells whose traversal is complete
and whose protected occupancy regions are confirmed
vacant. At completion checks or periodic clearing
events every $N_T$ steps, the supervisor updates
\begin{equation}
\bar{\mathcal W}(k)
\leftarrow
\bar{\mathcal W}(k)\setminus\mathcal F(k),
\qquad
\mathcal W(k)
\leftarrow
\mathcal V\setminus\bar{\mathcal W}(k).
\label{eq:cell_release}
\end{equation}
Released cells become eligible for subsequent
allocation, subject to the geometric separation
condition \eqref{eq:separation_condition}.
Thus, continuous resource reuse preserves physical
separation under bounded tracking error.

\subsubsection{Off-Nominal Reconfiguration}
\label{sec:safety_offnominal}

Under nominal operation, keep-out regions represent static obstacles and
permanent no-fly zones, and requests are processed according to a
first-come, first-served (FCFS) policy. An off-nominal event modifies the
affected keep-out geometry, triggering local skyroad regeneration and
selective replanning.

\noindent\textbf{Emergency landing:}
Consistent with FAA heliport-design guidance on dimension-based,
obstacle-free safety areas~\cite{FAA2023HeliportDesign}, a helicopter
landing at
$\mathbf r_{\mathrm{emg}}\in\mathcal{P}^{\mathrm{emg}}_h$
is modeled as a temporary protected region with horizontal extent
\begin{equation}
\rho_{\mathrm{emg}}
=
1.10\,d_{\mathrm{roof}}+\frac{R_D}{3},
\label{eq:rho_emg}
\end{equation}
where $d_{\mathrm{roof}}$ is the rooftop half-diagonal and
$R_D=5~\mathrm{m}$ is the prescribed rotor-diameter safety parameter.
The rotor footprint is conservatively enclosed by a square-prismatic
keep-out region $\mathcal{R}^{\mathrm{emg}}_h$ extending from the
landing layer $h_{\mathrm{emg}}$ to the uppermost layer:
\begin{equation}
\bar{\mathcal{R}}_h
=
\mathcal{R}_h\cup\mathcal{R}^{\mathrm{emg}}_h.
\label{eq:emg_keepout}
\end{equation}
The harmonic field is recomputed only on affected layers, and routes
intersecting the modified region are replanned on the updated graph.

\begin{figure}[!t]
    \centering
    \begin{minipage}[t]{0.52\columnwidth}
        \centering
        \includegraphics[width=\linewidth]{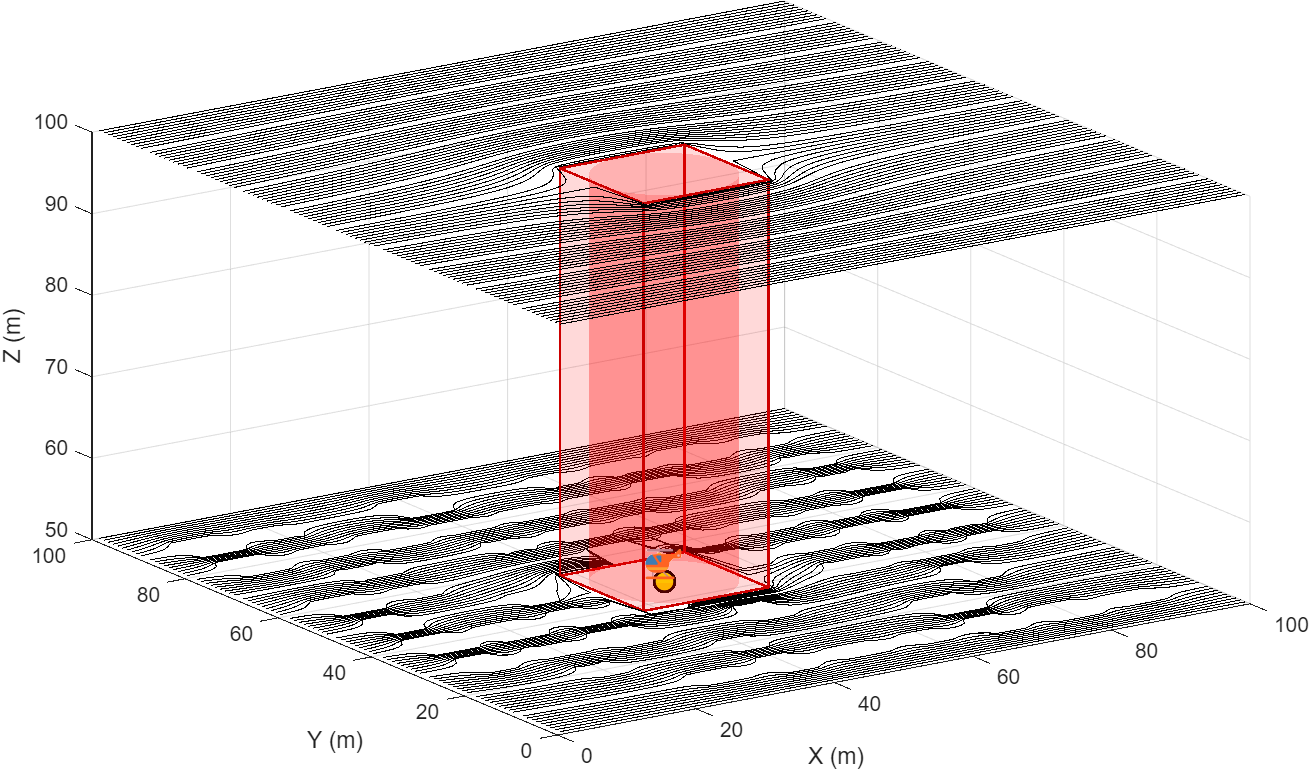}
        \vspace{-1mm}
        \centerline{\footnotesize (a)}
    \end{minipage}\hfill
    \begin{minipage}[t]{0.48\columnwidth}
        \centering
        \includegraphics[width=\linewidth]{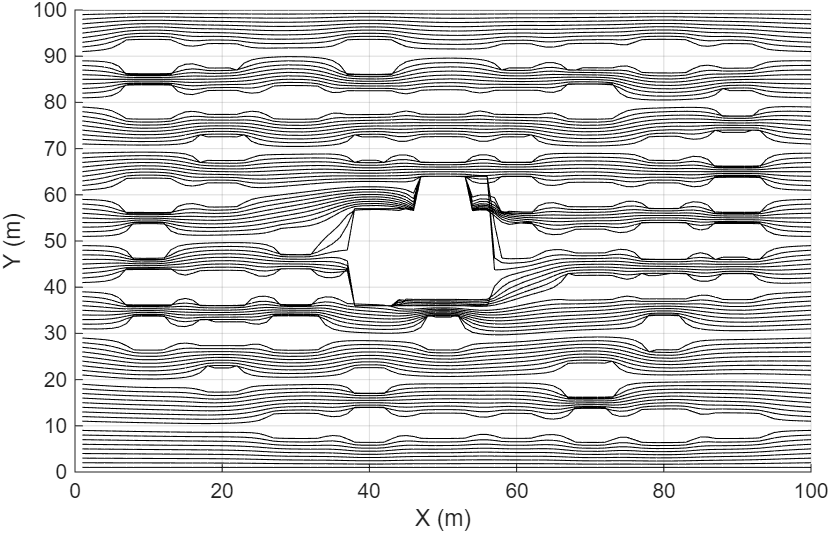}
        \vspace{-1mm}
        \centerline{\footnotesize (b)}
    \end{minipage}
    \caption{Emergency operation on layer 4: (a) rooftop helicopter
    landing and (b) modified streamlines around the resulting
    keep-out region.}
    \label{fig:emergency_layer4}
\end{figure}

\noindent\textbf{In-flight failure:}
A UAS failure at
$\mathbf r_{\mathrm{fail}}\in\mathcal{P}^{\mathrm{fail}}_h$
is modeled as a descending conical-frustum hazard whose radius increases
from $3~\mathrm{m}$ at the failure layer to $15~\mathrm{m}$ at ground
level, representing increasing position uncertainty during uncontrolled
descent. The hazard is activated sequentially across the affected layers:
\begin{equation}
\bar{\mathcal{R}}_h
=
\mathcal{R}_h\cup\mathcal{R}^{\mathrm{fail}}_h,
\qquad
h=h_{\mathrm{fail}},\ldots,1.
\label{eq:failure_keepout}
\end{equation}
As the hazard descends, the harmonic field is recomputed only on affected
layers. Routes intersecting the resulting keep-out region are replanned,
while unaffected routes remain unchanged.

\begin{figure}[!t]
    \centering
    \begin{minipage}[t]{0.50\columnwidth}
        \centering
        \includegraphics[width=\linewidth]{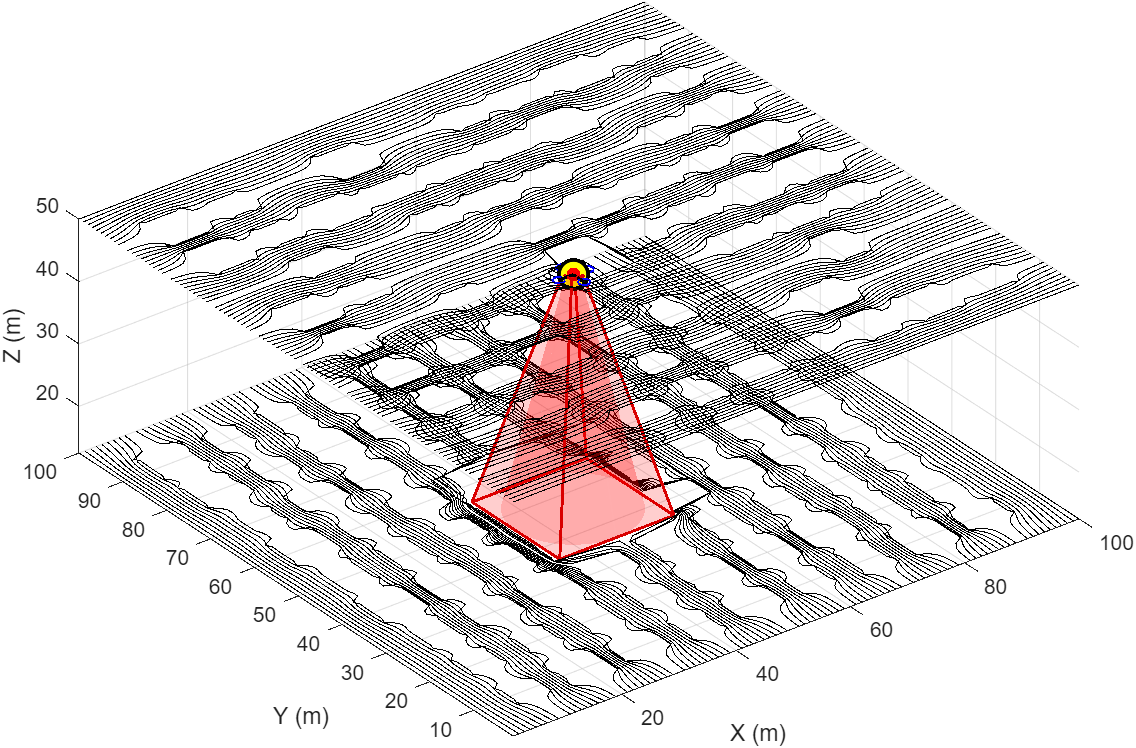}
        \vspace{-1mm}
        \centerline{\footnotesize (a)}
    \end{minipage}\hfill
    \begin{minipage}[t]{0.485\columnwidth}
        \centering
        \includegraphics[width=\linewidth]{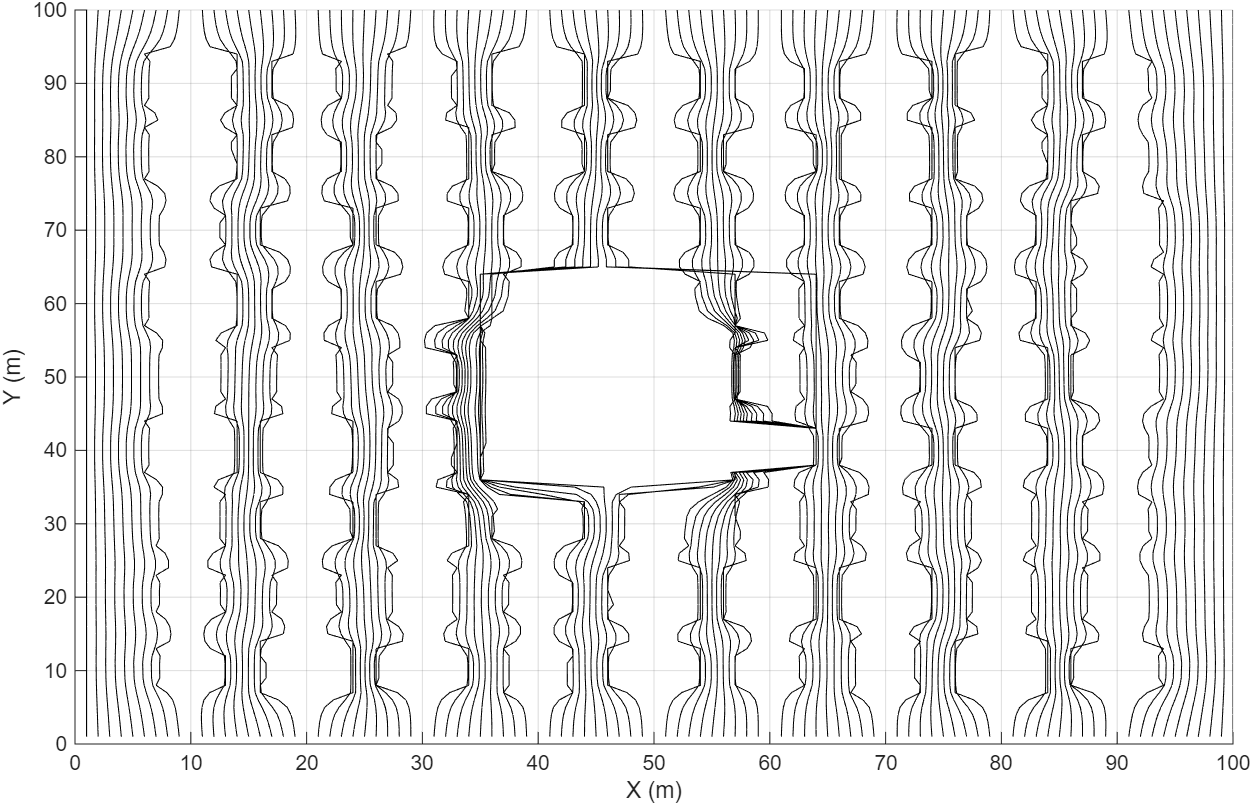}
        \vspace{-1mm}
        \centerline{\footnotesize (b)}
    \end{minipage}
    \caption{UAS-failure response on layer 1: (a) descending failure
    hazard and (b) locally modified streamlines around the resulting
    keep-out region.}
    \label{fig:failure_layer1}
\end{figure}


\subsubsection{Temporal Specification of Supervisory Operation}
\label{subsec:ltl}

The preceding mechanisms define the state transitions of
the C-UTM supervisor. Their principal behavioral requirements
are expressed using linear temporal logic (LTL), where
$\square$, $\Diamond$, and $\bigcirc$ denote ``always,''
``eventually,'' and ``next,'' respectively.
For UAS $i$ and cells $w,v\in\mathcal V$, define
\begin{align*}
\mathsf{req}_i &: \text{request $i$ has been submitted},\\
\mathsf{acc}_i &: \text{request $i$ has been admitted},\\
\mathsf{rej}_i &: \text{request $i$ has been rejected},\\
\mathsf{occ}_i(w) &: \text{UAS $i$ occupies cell $w$},\\
\mathsf{res}_i(w) &: \text{cell $w$ is reserved for UAS $i$},\\
\mathsf{safe}_i(w) &: d_{\mathrm{clr}}(w)\geq\mu_i+\eta_i,\\
\mathsf{next}_i(w,v) &: \text{$v$ follows $w$ on $\mathcal P_i^*$},\\
\mathsf{done}_i &: \text{UAS $i$ has completed its route},\\
\mathsf{aff}_i &: \text{route of UAS $i$ is affected},\\
\mathsf{replan}_i &: \text{UAS $i$ is scheduled for replanning}.
\end{align*}

Define the geometric conflict predicate
\[
\mathsf{conf}_{ij}(u,v)
\iff
\mathcal B_i(u)\cap\mathcal B_j(v)\neq\emptyset.
\]
Assuming fair request processing, the supervisory
requirements are:

\noindent\textbf{P1) Request resolution:}
every submitted request is eventually admitted or rejected,
\begin{equation}
\square\left[
\mathsf{req}_i
\rightarrow
\Diamond(\mathsf{acc}_i\vee\mathsf{rej}_i)
\right].
\label{eq:ltl_request}
\end{equation}

\noindent\textbf{P2) Conflict-free reservation:}
geometrically conflicting resources cannot be
simultaneously reserved for distinct UAS,
\begin{equation}
\square\left[
\bigwedge_{\substack{i\neq j\\u,v\in\mathcal V}}
\left(
\mathsf{conf}_{ij}(u,v)
\rightarrow
\neg[
\mathsf{res}_i(u)\wedge\mathsf{res}_j(v)
]
\right)
\right].
\label{eq:ltl_exclusive_reservation}
\end{equation}

\noindent\textbf{P3) Reservation-consistent and safe occupancy:}
a UAS occupies only reserved cells satisfying
its physical-clearance requirement,
\begin{equation}
\square\left[
\bigwedge_i
\bigwedge_{w\in\mathcal V}
\left(
\mathsf{occ}_i(w)
\rightarrow
[
\mathsf{res}_i(w)\wedge\mathsf{safe}_i(w)
]
\right)
\right].
\label{eq:ltl_safe_occupancy}
\end{equation}

\noindent\textbf{P4) Directed path progression:}
successive occupancies remain in the current cell
or follow the reserved directed path,
\begin{equation}
\square\left[
\mathsf{occ}_i(w)
\rightarrow
\bigcirc\left(
\mathsf{occ}_i(w)
\vee
\bigvee_{v\in\mathcal V}
[
\mathsf{next}_i(w,v)\wedge\mathsf{occ}_i(v)
]
\right)
\right].
\label{eq:ltl_transition}
\end{equation}

\noindent\textbf{P5) Resource release:}
after route completion, all associated reservations
are eventually released,
\begin{equation}
\square\left[
\mathsf{done}_i
\rightarrow
\Diamond\left(
\bigwedge_{w\in\mathcal V}
\neg\mathsf{res}_i(w)
\right)
\right].
\label{eq:ltl_release}
\end{equation}

\noindent\textbf{P6) Off-nominal recovery:}
a UAS whose reserved route is affected by a topology change is eventually
scheduled for replanning,
\begin{equation}
\square\left[
\mathsf{aff}_i
\rightarrow
\Diamond\mathsf{replan}_i
\right].
\label{eq:ltl_replan}
\end{equation}

Specifications \eqref{eq:ltl_request}--\eqref{eq:ltl_replan} define the
intended supervisory behavior of C-UTM.
Request processing addresses P1; geometric filtering
and atomic reservations support P2 and P3;
reserved-path execution addresses P4; completion
checks and periodic clearing support P5; and
selective replanning addresses P6.
These specifications serve as design requirements
under fair request processing, reliable occupancy
confirmation, and bounded tracking error, rather
than formally verified guarantees.
Algorithm~\ref{alg2} implements the corresponding
supervisory mechanisms.


\subsubsection{$A^{*}$ Routing and Optimality}
\label{subsec:astar}

Given the UAS-specific accessible graph
$\mathcal{G}(\mathcal{W}_i(k),\mathcal{X}_i(k))$, C-UTM uses $A^{*}$
to compute a minimum-cost route from initial node
$i_0\in\mathcal{W}_i(k)$ to goal node
$i_g\in\mathcal{W}_i(k)$. For node $j\in\mathcal{W}_i(k)$, define the
Euclidean heuristic
\begin{equation}
H(j)
=
\sqrt{
(x_j-x_{i_g})^2+
(y_j-y_{i_g})^2+
(z_j-z_{i_g})^2
},
\label{eq:astar_heuristic}
\end{equation}
where $(x_j,y_j,z_j)$ denotes the spatial location of node $j$.
Its admissible neighborhood is
\begin{equation}
\mathcal{N}_{j,k}^{i}
=
\left\{
\ell\in\mathcal{W}_i(k):
(j,\ell)\in\mathcal{X}_i(k)
\right\},
\label{eq:astar_neighbors}
\end{equation}
with edge cost
\begin{equation}
c(j,\ell)
=
\sqrt{
(x_j-x_\ell)^2+
(y_j-y_\ell)^2+
(z_j-z_\ell)^2
},
~
\ell\in\mathcal{N}_{j,k}^{i}.
\label{eq:astar_cost}
\end{equation}

Because $H(j)$ is the Euclidean distance to the goal, the triangle
inequality gives
\begin{equation}
H(j)
\leq
c(j,\ell)+H(\ell),
\qquad
(j,\ell)\in\mathcal{X}_i(k),
\label{eq:astar_consistency}
\end{equation}
so $H$ is consistent and therefore admissible. Hence, $A^{*}$ returns
a minimum-cost path on the current UAS-specific accessible graph whenever
one exists.


\subsubsection{C-UTM Supervisory Algorithm}
\label{subsec:cutm_operation}

Algorithm~\ref{alg2} integrates resource management, vehicle-specific
geometric filtering, route allocation, and off-nominal reconfiguration.
For compactness, define \(\mathrm{ROUTE}(i)\) as the routing operation that maps request endpoints to skyroad nodes, constructs the UAS-specific feasible graph \(\mathcal G(\mathcal W_i(k),\mathcal X_i(k))\) using \eqref{eq:vehicle_feasible_set} and \eqref{eq:vehicle_feasible_edges}, excludes resources geometrically conflicting with existing reservations according to \eqref{eq:separation_condition}, and applies \(A^*\) to obtain \(\mathcal P_i^*\). It returns \(\mathcal P_i^*=\varnothing\) if the endpoints are invalid or no feasible path exists. Before admission, the supervisor revalidates geometric compatibility and commits the complete route reservation atomically. Nominal requests are processed in FCFS order. Emergency
requests receive priority and, if no feasible route exists, may preempt
future reservations of at most $N_P$ nominal UAS. Occupied cells remain
protected, and interrupted nominal UAS are subsequently replanned.

\begin{algorithm}[!t]
\caption{C-UTM Supervisory Operation}
\label{alg2}
\begin{algorithmic}[1]
\State \textbf{Initialize:}
$k\gets0$, $\bar{\mathcal W}\gets\emptyset$,
$\mathcal W\gets\mathcal V$, $\mathcal Q\gets\emptyset$

\While{system active}

    \If{$k\bmod N_T=0$ \textbf{or} completion check occurs}
        \State Release completed cells $\mathcal F$ using
        \eqref{eq:cell_release}
    \EndIf
    \State Reconstruct $\mathcal W$ and $\mathcal X$

    \If{off-nominal event}
        \State Update affected skyroads, $\mathcal V$, and $\mathcal E$
        \State Release future reservations; retain occupied cells.
        \State Replan affected UAS using \textsc{Route}
    \Else
        \If{new nominal request $i$}
            \State Append $i$ to FCFS queue $\mathcal Q$
        \EndIf

        \If{new emergency request $i$}
            \State $\mathcal P_i^*\gets\textsc{Route}(i)$
            \If{$\mathcal P_i^*=\emptyset$}
                \State Preempt up to $N_P$ UAS reservations
                \State $\mathcal P_i^*\gets\textsc{Route}(i)$;
                replan interrupted UAS
            \EndIf
            \State Atomically validate and reserve $\mathcal P_i^*$ under (\ref{eq:separation_condition}); 
            \State otherwise reject $i$.
        \EndIf

        \If{$\mathcal Q\neq\emptyset$}
            \State Remove head request $i$ from $\mathcal Q$
            \State $\mathcal P_i^*\gets\textsc{Route}(i)$
            \State Reserve $\mathcal P_i^*$ if feasible; else reject $i$.
        \EndIf
    \EndIf

    \State Update $\bar{\mathcal W}$, $\mathcal W$, and $\mathcal X$;
    $k\gets k+1$

\EndWhile
\end{algorithmic}
\end{algorithm}

\vspace{-0.3cm}
\section{Simulation Results}
\label{Results}

The simulation results are organized into nominal UTM operation and resilient UTM
operation under contingencies and increased demand.
\vspace{-0.4cm}
\subsection{Nominal UTM}
\label{sec:nominal-utm}

\begin{figure}[!t]
\centering
\includegraphics[width=0.95\columnwidth,keepaspectratio]{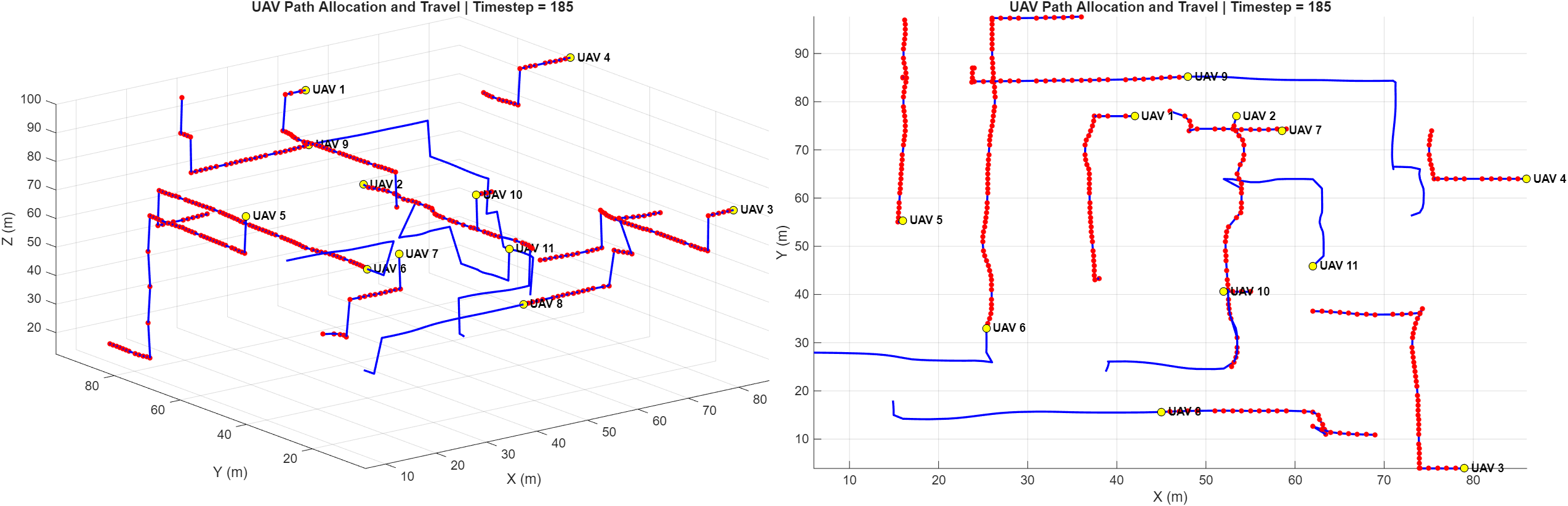}
\vspace{-0.4cm}
\caption{Request event at $t=185$: 3D (left) and 2D (right) views of
allocated (blue) and traversed (red) paths.}
\label{a1+b1}
\end{figure}
\begin{figure}[!t]
\centering
\includegraphics[width=0.95\columnwidth,keepaspectratio]{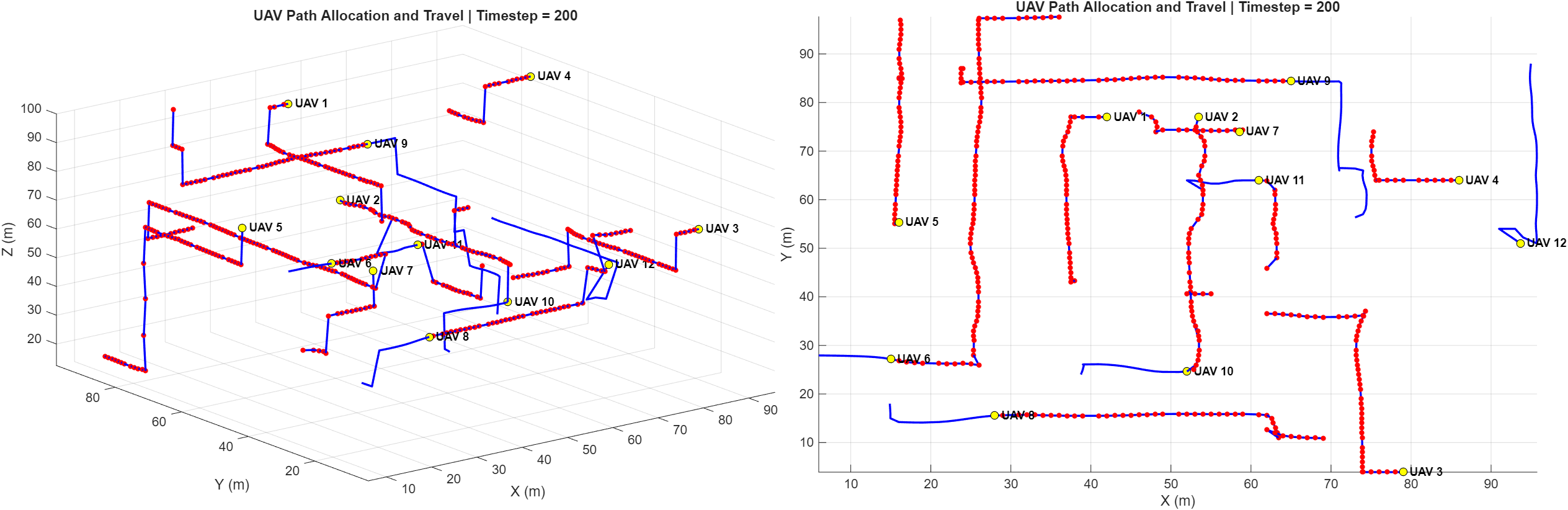}
\caption{Periodic clearing at $t=200$, with the same path notation as
Fig.~\ref{a1+b1}.}
\label{a2+b2}
\end{figure}
\begin{figure}[!t]
\centering
\includegraphics[width=0.95\columnwidth,keepaspectratio]{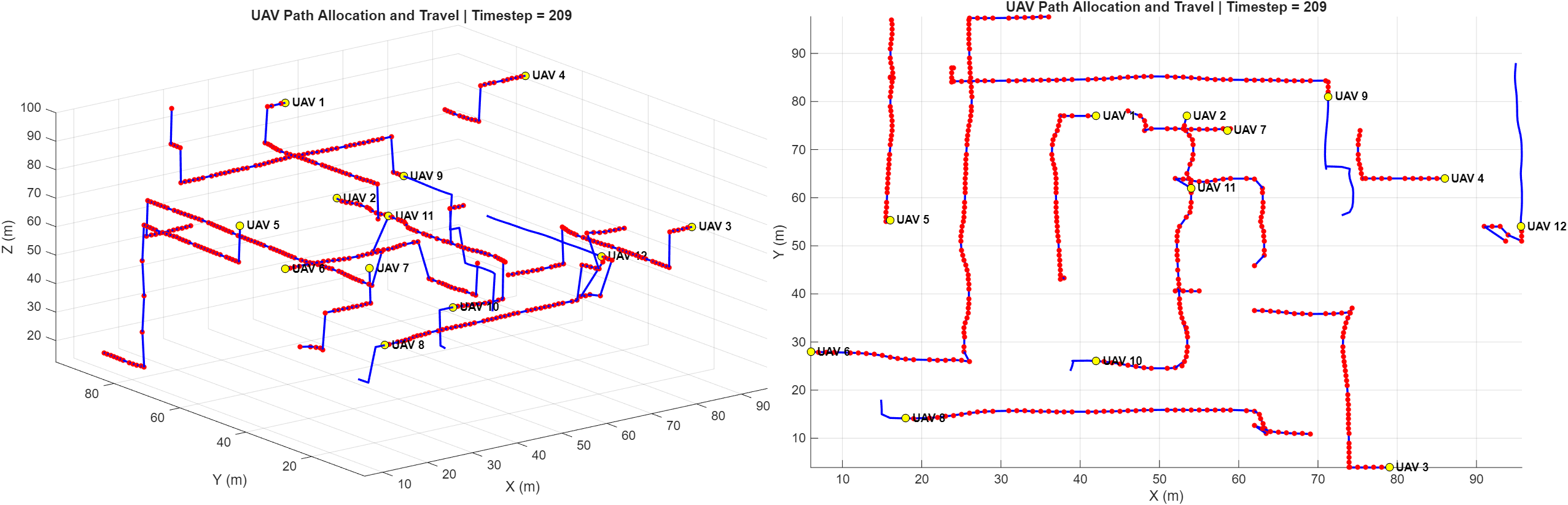}
\caption{Recorded completion check at $t=209$, with the same path
notation as Fig.~\ref{a1+b1}.}
\label{a3+b3}
\end{figure}

The fixed skyroads in Fig.~\ref{full_airspace} form the persistent
network for online admission. Each accepted request receives a complete
directed path on the available graph while existing reservations remain
protected. Table~\ref{Table} lists the request times, maximum usage
durations, and completion-check times for the 20 UAS. Figures~\ref{a1+b1}--\ref{a3+b3} show UAS~11's request at time step,
$t=185$, periodic clearing at $t=200$, and completion check at $t=209$.
Clearing releases traversed cells while preserving the fixed skyroads
and untraversed reservations. Completion checks recover eligible
resources without changing unrelated routes.

\begin{table}[!t]
\centering
\footnotesize
\setlength{\tabcolsep}{4.0pt}
\renewcommand{\arraystretch}{1.05}
\caption{Request, maximum usage, and completion-check times for the 20 UAS.}
\vspace{-0.3cm}
\resizebox{\columnwidth}{!}{%
\begin{tabular}{@{}c*{10}{c}@{}}
\hline
UAS
& 1 & 2 & 3 & 4 & 5 & 6 & 7 & 8 & 9 & 10 \\
\hline
$T_{\mathrm{request}}$
& 5 & 18 & 44 & 90 & 113 & 116 & 155 & 156 & 157 & 181 \\
$T_{\max}$
& 37 & 40 & 49 & 20 & 44 & 92 & 16 & 59 & 78 & 33 \\
$T_{\mathrm{check}}$
& 42 & 58 & 93 & 110 & 157 & 208 & 171 & 215 & 235 & 214 \\
\hline
UAS
& \cellcolor{blue!15}11 & 12 & 13 & 14 & 15
& 16 & 17 & 18 & 19 & 20 \\
\hline
$T_{\mathrm{request}}$
& \cellcolor{blue!15}185 & 200 & 212 & 225 & 231
& 239 & 252 & 260 & 343 & 480 \\
$T_{\max}$
& \cellcolor{blue!15}24 & 40 & 77 & 67 & 32
& 18 & 46 & 47 & 56 & 22 \\
$T_{\mathrm{check}}$
& \cellcolor{blue!15}209 & 246 & 289 & 292 & 263
& 257 & 298 & 307 & 399 & 502 \\
\hline
\end{tabular}%
}
\label{Table}
\end{table}

\begin{figure}[!t]
\centering
\includegraphics[width=\columnwidth,keepaspectratio]{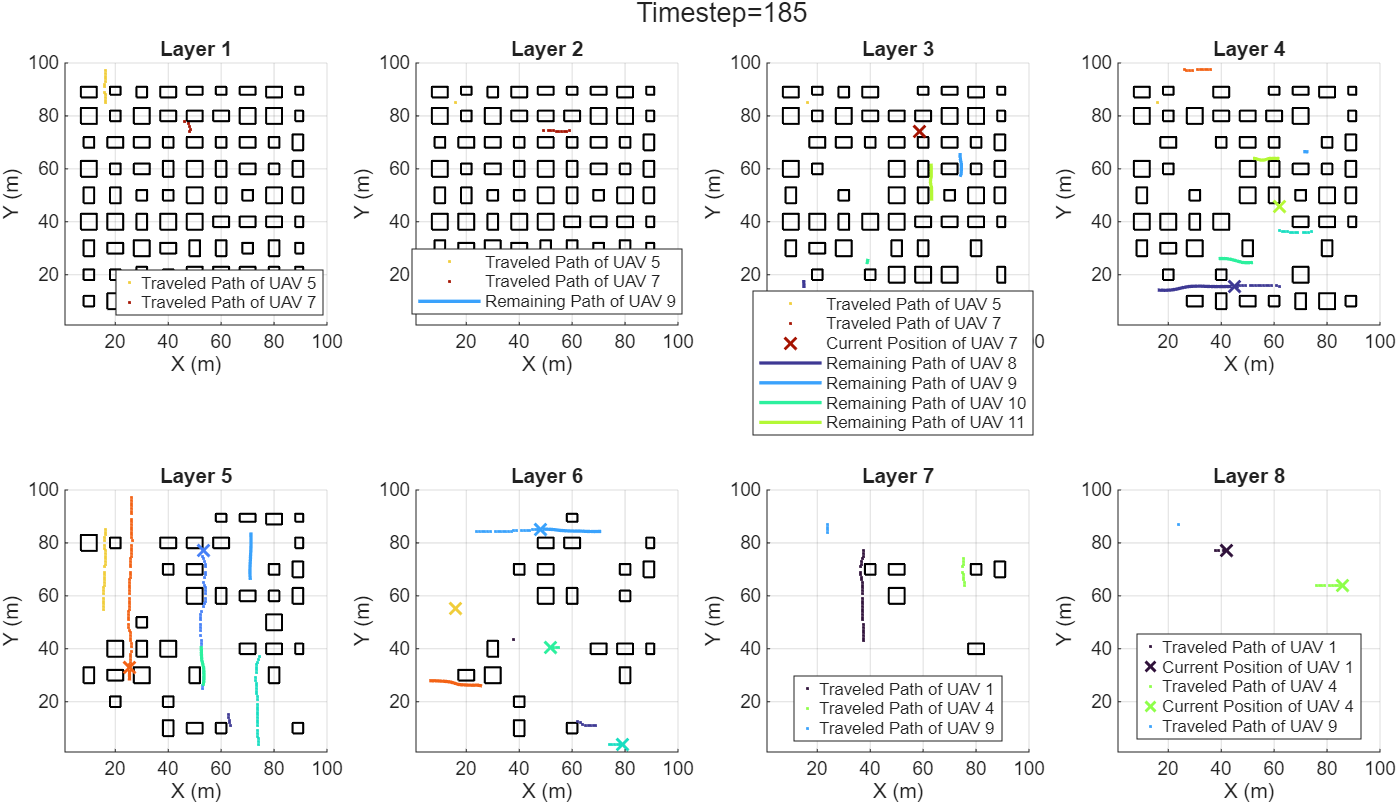}
\vspace{-0.6cm}
\caption{Layer-wise allocations at the request event, $t=185$.}
\label{T_request}
\end{figure}

\begin{figure}[!t]
\centering
\includegraphics[width=\columnwidth,keepaspectratio]{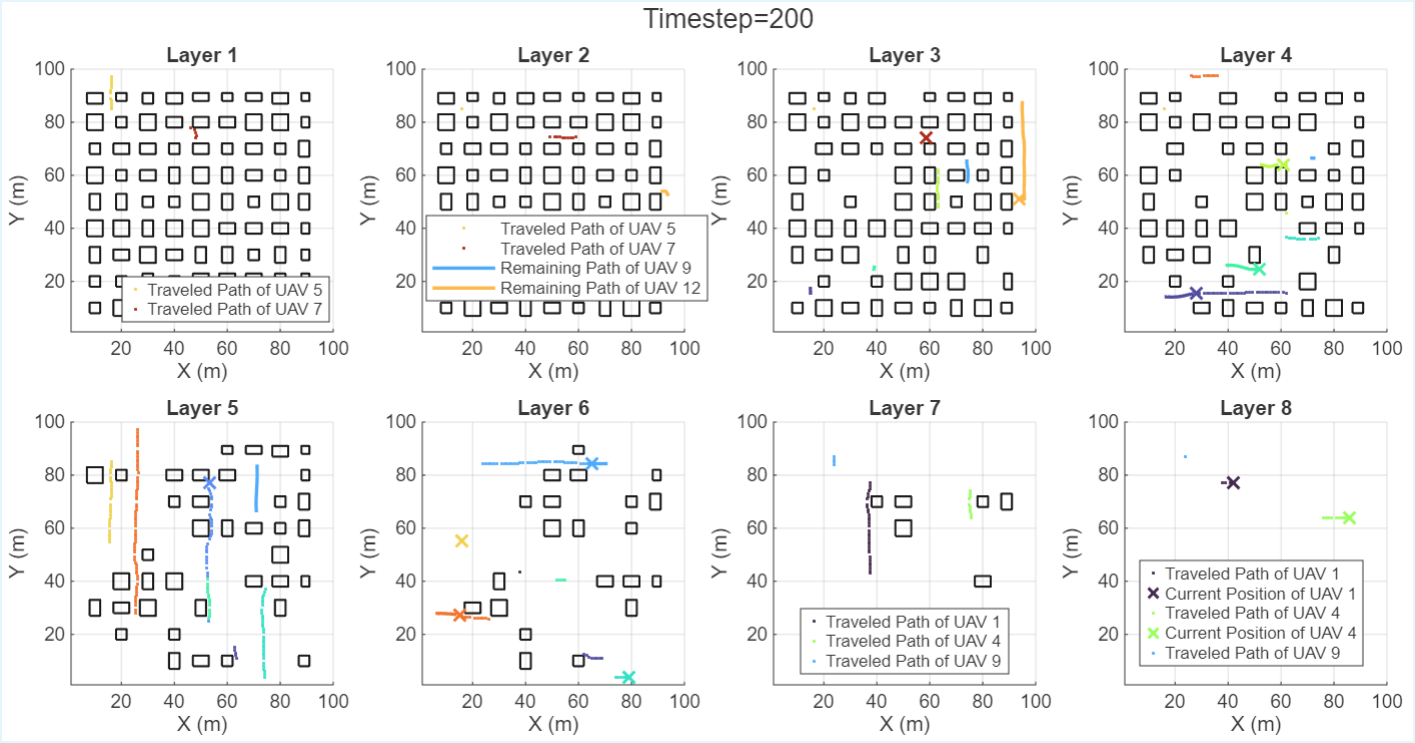}
\vspace{-0.6cm}
\caption{Layer-wise allocations at periodic clearing, $t=200$.}
\label{T_clear}
\end{figure}

\begin{figure}[!t]
\centering
\includegraphics[width=\columnwidth,keepaspectratio]{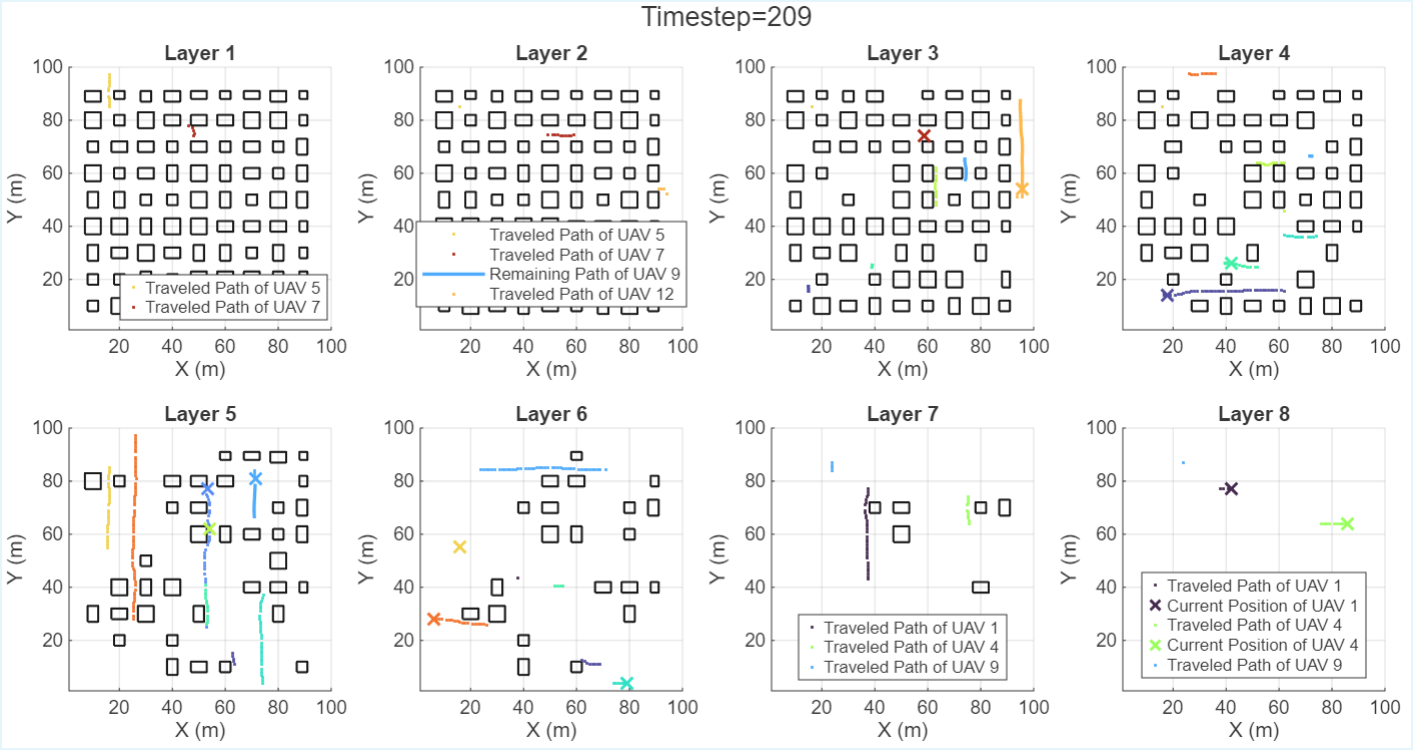}
\vspace{-0.4cm}
\caption{Layer-wise allocations at the completion check, $t=209$.}
\label{T_check}
\end{figure}

The corresponding layer-wise views in
Figs.~\ref{T_request}--\ref{T_check} show traffic concentrated on
layers 3--6. Solid and dotted curves denote allocated and traversed
path portions, respectively; crosses indicate current positions.
UAS~11 enters on layer~4 at $t=185$ and reaches its goal on layer~5
by $t=209$. Remaining reservations shorten as vehicles progress,
and released segments become available for subsequent requests.

\begin{figure}[!h]
\centering
\includegraphics[width=\columnwidth,keepaspectratio]
{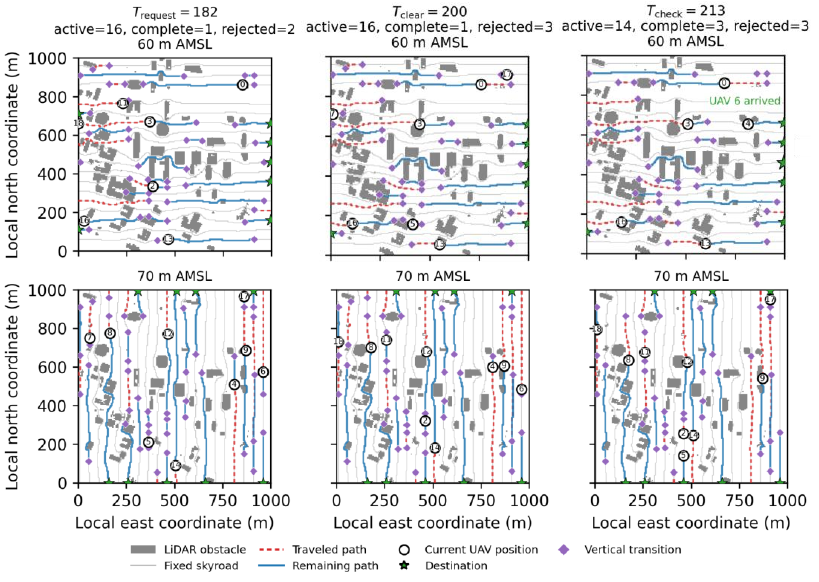}
\vspace{-0.8cm}
\caption{Brooklyn operation: traversed segments (red dotted),
remaining reservations (blue), positions (circles),
destinations (stars), and vertical transitions (diamonds).}
\label{fig:brooklyn_operation_sequence}
\end{figure}

\begin{figure}[!h]
\centering
\includegraphics[width=\columnwidth,keepaspectratio]
{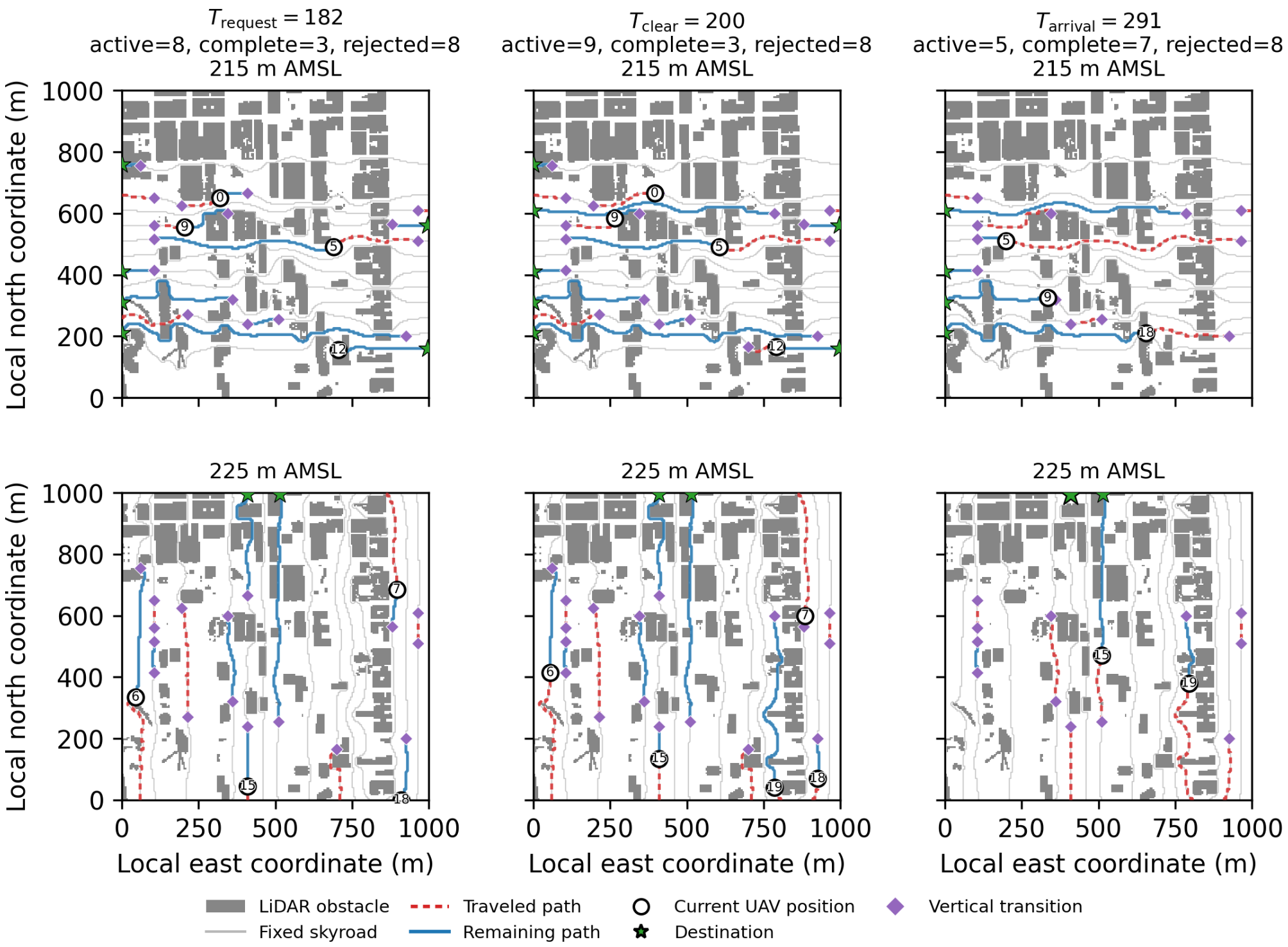}
\vspace{-0.8cm}
\caption{Chicago operation: traversed segments (red dotted),
remaining reservations (blue), positions (circles),
destinations (stars), and vertical transitions (diamonds).}
\label{fig:chicago_operation_sequence}
\end{figure}

The same allocation and resource-release framework is evaluated on
LiDAR-derived skyroad networks in Brooklyn and Chicago. In Brooklyn,
Fig.~\ref{fig:brooklyn_operation_sequence} shows request evaluation
at $t=182$, clearing at $t=200$, and the updated state at $t=213$.
Rejections increase from two to three, and 14 UAS remain active with
three completed flights at $t=213$. Clearing releases traversed cells
while retaining outstanding reservations. In Chicago, Fig.~\ref{fig:chicago_operation_sequence} shows eight
active flights, three completed flights, and eight rejected requests
at $t=182$. The active population increases to nine at $t=200$;
by $t=291$, seven flights are complete and five remain active.

Admission requires valid skyroad endpoints and a complete directed,
reservation-compatible route. Rejection denotes an admission failure;
an accepted flight still active at step~500 is classified as unfinished.
As summarized in Table~\ref{tab:nominal_city_operation}, Brooklyn
accepts 17 of 20 requests and completes 16, whereas Chicago accepts
12 and completes 11. One accepted flight remains unfinished in each
city. Acceptance is $85.0\%$ and $60.0\%$, respectively, and completion
among accepted flights is $94.1\%$ and $91.7\%$. Mean accepted path
costs are $1123.73$ and $1007.33~\mathrm{m}$, and minimum sampled separations
are $10.0$ and $15.0~\mathrm{m}$. Chicago's higher rejection rate
coincides with greater occupied airspace; different physical
origin--destination sets preclude a causal cross-city comparison.

\begin{table}[!t]
\centering
\caption{Real-city operational outcomes.}
\vspace{-0.3cm}
\label{tab:nominal_city_operation}
\scriptsize
\setlength{\tabcolsep}{3pt}
\renewcommand{\arraystretch}{1.05}
\begin{tabular}{@{}lcc@{}}
\hline
Metric & Brooklyn & Chicago \\
\hline
Submitted requests & 20 & 20 \\
Accepted requests & 17 & 12 \\
Rejected requests & 3 & 8 \\
Completed by step 500 & 16 & 11 \\
Accepted but unfinished & 1 & 1 \\
Acceptance (\%) & 85.0 & 60.0 \\
Completion among accepted (\%) & 94.1 & 91.7 \\
Mean accepted path cost (m) & 1123.73 & 1007.33 \\
Minimum sampled separation (m) & 10.0 & 15.0 \\
\hline
\end{tabular}
\end{table}
\vspace{-0.3cm}
\subsection{Resilient UTM}
\label{sec:resilient-utm}
 The synthetic airspace
uses a $91\times91$ horizontal grid and eight layers separated by
$12.5~\mathrm{m}$ (Fig.~\ref{full_airspace}). The reference experiment
submits 20 requests over 500 time steps, with traversed reservations
released every $N_T=50$ steps. Requests are evaluated at
$T_{\mathrm{request}}$ and completion checks at $T_{\mathrm{check}}$.
Vehicles advance through allocated graph nodes. The experiments assess
supervisory allocation and resource management.
Resilience is examined through geometry-changing contingencies,
priority access during demand surges, and increased traffic loading in synthetic-airspace.
The increased-load experiment retains the nominal controller and
assesses its response to higher demand without introducing a
geometric contingency.

\subsubsection{Off-nominal reconfiguration}
\label{sec:off_nominal}

\begin{figure*}[!t]
\centering
\includegraphics[width=\textwidth,keepaspectratio]
{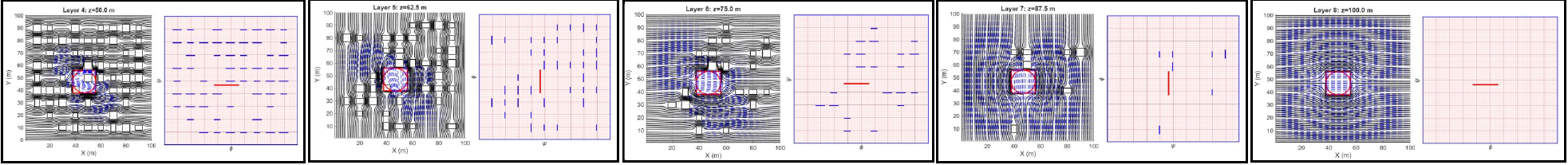}
\vspace{-0.8cm}
\caption{Emergency-landing reconfiguration on layers 4--8:
nominal (blue dashed) and modified (black solid) streamlines in
operational (left) and planning (right) spaces.}
\label{Emg_1}
\end{figure*}

\begin{figure*}[!t]
\centering
\includegraphics[width=\textwidth,keepaspectratio]
{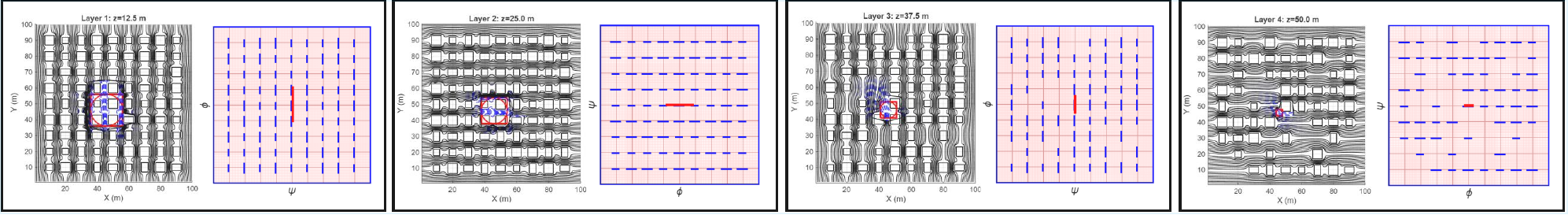}
\vspace{-0.8cm}
\caption{Failure-induced reconfiguration on layers 1--4, using the
notation of Fig.~\ref{Emg_1}.}
\label{Fail_1}
\end{figure*}

A helicopter-landing constraint is active during $t=20$--39,
followed by a UAS-failure constraint during $t=40$--59. These events
modify keep-out geometry rather than request priority.
Figures~\ref{Emg_1} and~\ref{Fail_1} compare nominal (blue dashed)
and modified (black solid) streamlines in operational and planning
spaces. The landing affects layers 4--8, whereas the failure affects
layers 1--4; unaffected layers retain their nominal fields.

\begin{figure}[!t]
\centering
\includegraphics[width=0.9\columnwidth,keepaspectratio]
{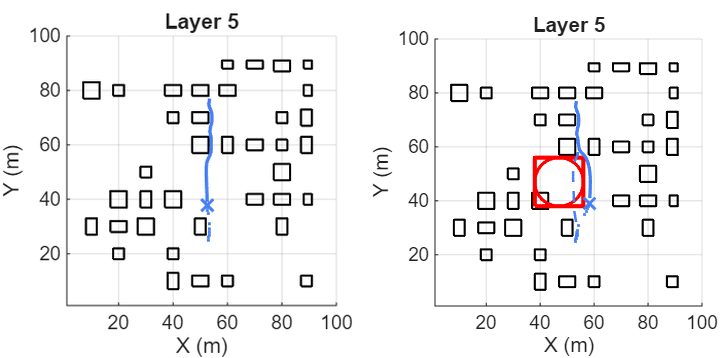}
\vspace{-0.3cm}
\caption{Nominal and replanned UAS paths around the emergency-landing
keep-out region.}
\label{Emg_2}
\end{figure}

\begin{figure}[!t]
\centering
\includegraphics[width=1.01\columnwidth,keepaspectratio]
{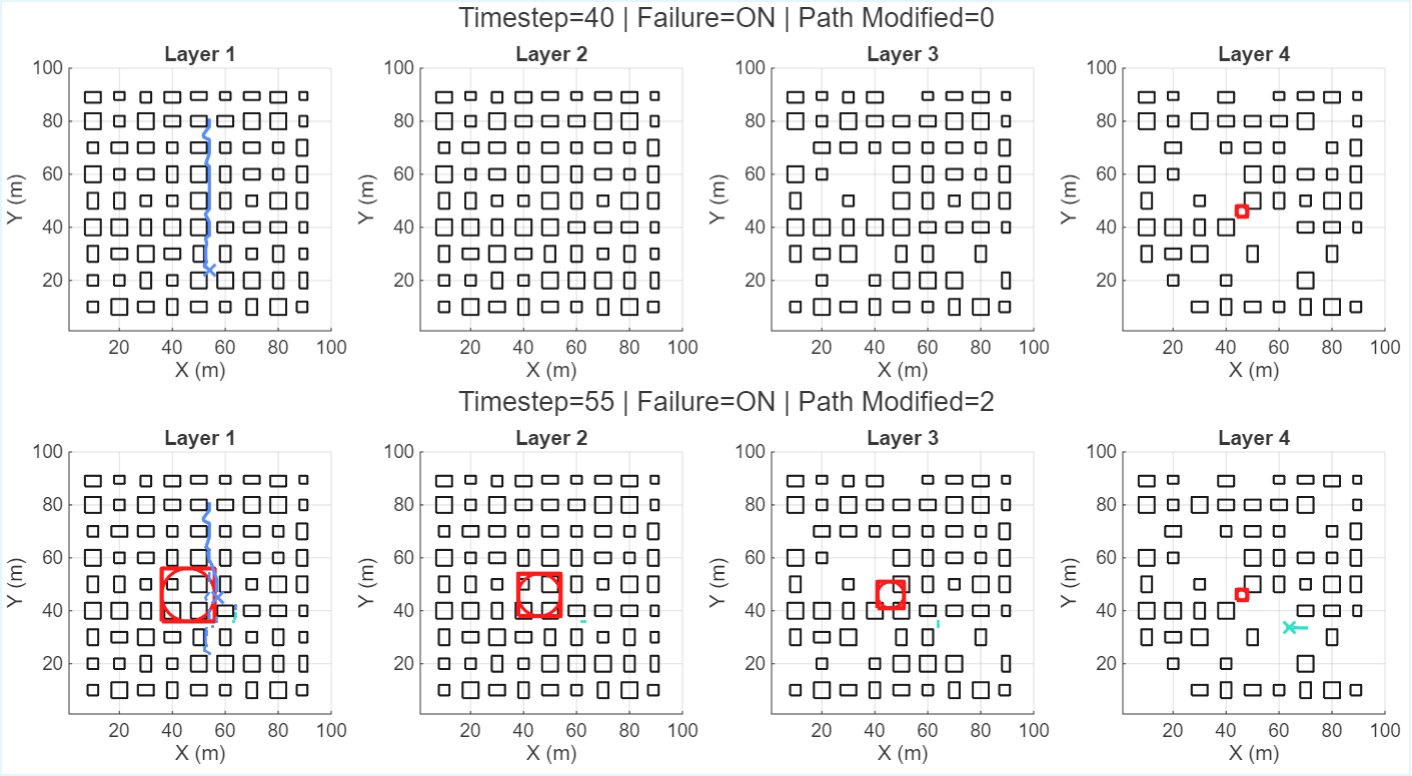}
\vspace{-0.6cm}
\caption{Descending failure hazard and associated local path
reconfiguration.}
\label{Fail_2}
\end{figure}

For the landing event, local detours avoid the protected region
and reconnect to downstream routes (Fig.~\ref{Emg_2}). The descending
failure hazard initially affects layer~4 at $t=40$ and reaches
layer~1 by $t=55$, where its horizontal extent is greatest
(Fig.~\ref{Fail_2}). Only intersecting routes are replanned,
illustrating local adaptation while preserving the nominal network
on unaffected layers.

\subsubsection{Traffic-surge and emergency-demand evaluation}
\label{sec:traffic-surge}

\begin{figure}[!t]
\centering
\includegraphics[width=\columnwidth,keepaspectratio]
{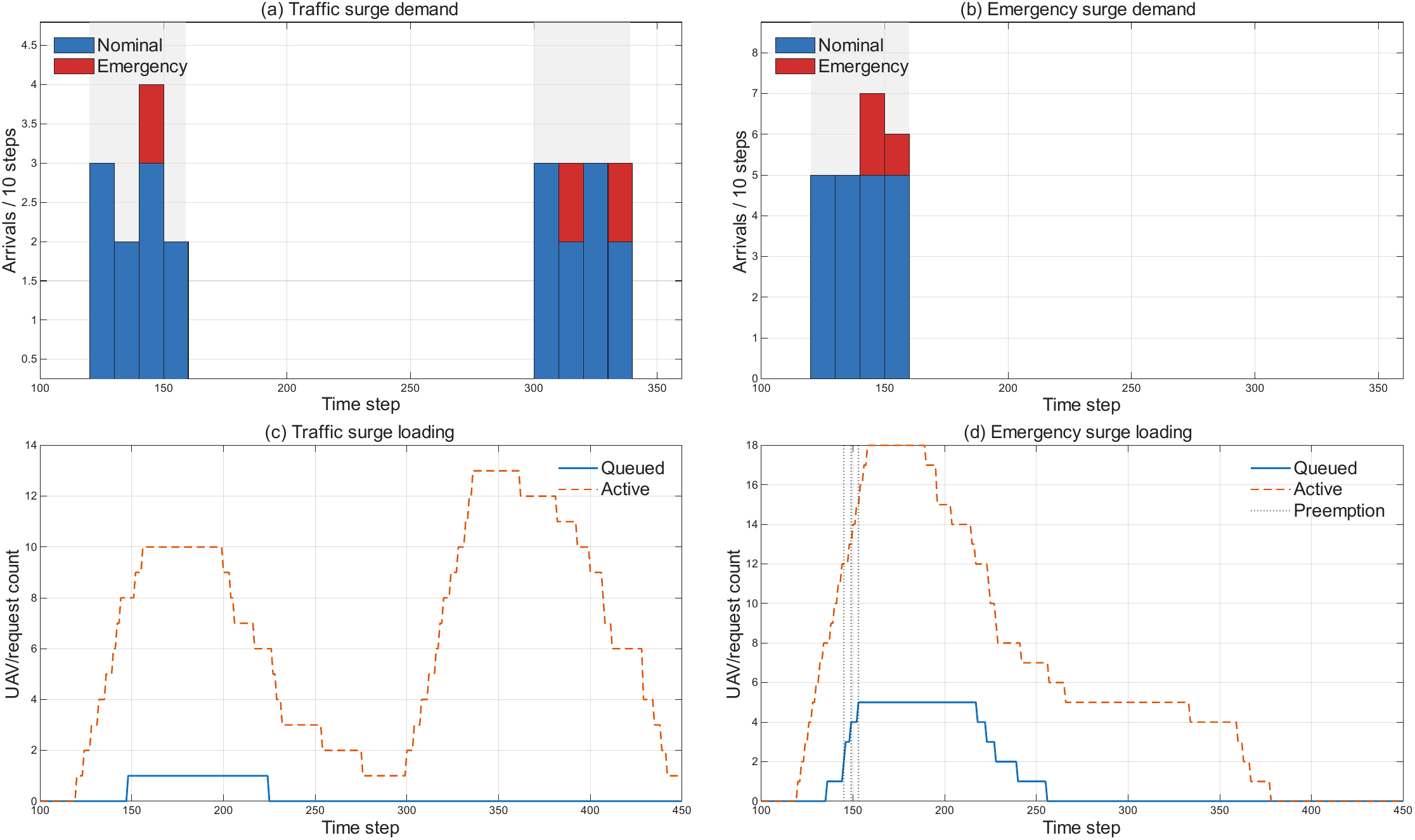}
\vspace{-0.5cm}
\caption{Traffic- and emergency-surge demand and resulting loading
under bounded-preemptive C-UTM.}
\label{fig:bounded-preemptive-surge}
\end{figure}

This evaluation examines demand concentration and priority access
on an unchanged skyroad graph. Both cases use 20 nominal and three
emergency requests. The reservation-aware $A^*$ allocator first
attempts emergency admission without interrupting active flights.
If no feasible route is found, bounded preemption releases future
reservations of at most $N_P=3$ nominal UAS while retaining their
currently occupied cells; interrupted routes are then replanned. Figure~\ref{fig:bounded-preemptive-surge} shows the demand profiles
and resulting network loading. The traffic-surge case distributes
arrivals over approximately $t=120$--156 and $t=300$--336, with
emergencies at $t=142$, 318, and 334. The emergency-surge case
concentrates all 23 arrivals within $t=120$--158, with emergencies
at $t=145$, 149, and 153.

Table~\ref{tab:bounded-preemptive-surge} shows that both cases
admit and complete all 23 requests, with no blocking and zero
emergency first-service delay. The separated bursts require no
preemption. Concentrated demand increases the maximum queue from
one to five requests, the maximum active population from 13 to 18,
and mean nominal first-service delay from 3.85 to 9.05 steps.
Three preemptions interrupt three of the 20 nominal flights
($15\%$), while mean system time increases from 101.91 to 114.30
steps. In these two realizations, bounded preemption maintains
immediate emergency access with additional nominal delay and
limited flight interruption.

\begin{table}[!t]
\centering
\caption{Demand-surge outcomes. Delays and system time are in
simulation steps.}
\vspace{-0.3cm}
\label{tab:bounded-preemptive-surge}
\scriptsize
\setlength{\tabcolsep}{3pt}
\renewcommand{\arraystretch}{1.05}
\begin{tabular}{@{}lcc@{}}
\hline
Metric & Traffic surge & Emergency surge \\
\hline
Preemptions & 0 & 3 \\
Emergency first-service delay & 0.00 & 0.00 \\
Nominal first-service delay & 3.85 & 9.05 \\
Mean system time & 101.91 & 114.30 \\
Disrupted nominal flights (\%) & 0.00 & 15.00 \\
Maximum queued requests & 1 & 5 \\
Maximum active UAS & 13 & 18 \\
Completion (\%) & 100 & 100 \\
\hline
\end{tabular}
\end{table}

\subsubsection{Scalability with increased UAS traffic}
\label{subsec:scalability}

The nominal controller is tested with 20 and 100 submitted requests
over the same 500-step horizon using ten matched realizations.
Each 20-request set is a subset of its corresponding 100-request
set, preserving arrival times and origin--destination pairs for
common requests. Table~\ref{tab:nominal_scalability} reports means
and standard deviations. Acceptance and completion are measured
relative to submitted requests; system time includes completed
flights only.

Fivefold demand increases throughput from approximately 3.6 to 18.2
completions per 100 steps and the mean maximum active population
from 7.4 to 35.0. Acceptance decreases from $100.0\%$ to $96.6\%$,
while completion remains near $91\%$ and mean system time increases
from 80.9 to 82.9 steps. Completion is below $100\%$ because some
accepted flights remain active at step~500; rejected requests also
contribute to the uncompleted fraction in the 100-request case.
Expanded $A^*$ states increase from $0.302\times10^6$ to
$1.556\times10^6$ per run, approximately $5.15$ times, and no
same-node occupancy conflicts are recorded. These results support
scalability over the tested range; larger-scale performance and
physical separation between simulation steps require further
evaluation.

\begin{table}[!t]
\centering
\caption{Nominal scalability over ten matched realizations
(mean $\pm$ standard deviation).}
\vspace{-0.3cm}
\label{tab:nominal_scalability}
\footnotesize
\setlength{\tabcolsep}{3pt}
\renewcommand{\arraystretch}{1.05}
\begin{tabular}{@{}lcc@{}}
\hline
Metric & 20 requests & 100 requests \\
\hline
Acceptance (\%) & $100.0\pm0.0$ & $96.6\pm2.5$ \\
Completion (\%) & $91.0\pm3.9$ & $91.1\pm3.2$ \\
Completions/100 steps & $3.6\pm0.2$ & $18.2\pm0.6$ \\
Maximum active UAS & $7.4\pm0.7$ & $35.0\pm1.6$ \\
Mean system time (steps) & $80.9\pm6.8$ & $82.9\pm3.6$ \\
$A^*$ expanded states/run ($10^6$)
& $0.302\pm0.049$ & $1.556\pm0.127$ \\
Same-node conflict steps & 0 & 0 \\
\hline
\end{tabular}
\end{table}

\vspace{-0.3cm}
\section{Conclusion}\label{Conclusion}
This paper presented a physics-informed C-UTM framework integrating harmonic generation of fixed directed skyroads, multilayer routing, reservation-based coordination, and contingency management. Synthetic and LiDAR-derived obstacles defined keep-out regions, while a supervisory controller used $A^*$ for online admission, route allocation, and resource release. Evaluations covered nominal traffic, emergency landings, in-flight failures, and increased demand. Localized reconfiguration and selective replanning limited disruption to unaffected traffic. Future work will examine communication latency, packet loss, link failures, incomplete traffic information, weather uncertainty, and prediction errors. Bird encounters and other noncooperative moving
obstacles will be investigated through onboard detection and avoidance, coordinated with temporary skyroad restrictions and selective replanning.
Further studies will incorporate vehicle dynamics, aerodynamic disturbances, actuator constraints, and path-tracking performance through onboard guidance and control, alongside stochastic decision-making using Markov decision processes and reinforcement
learning under realistic operational conditions.

\section*{Acknowledgment}
The authors used ChatGPT to correct grammatical errors, improve wording and enhance the readability of the text. All authors thoroughly reviewed and approved the final manuscript and take full responsibility for its content.

\bibliographystyle{IEEEtran}
\bibliography{references}

 \begin{IEEEbiography}[{\includegraphics[width=1in,height=1.25in,clip,keepaspectratio]{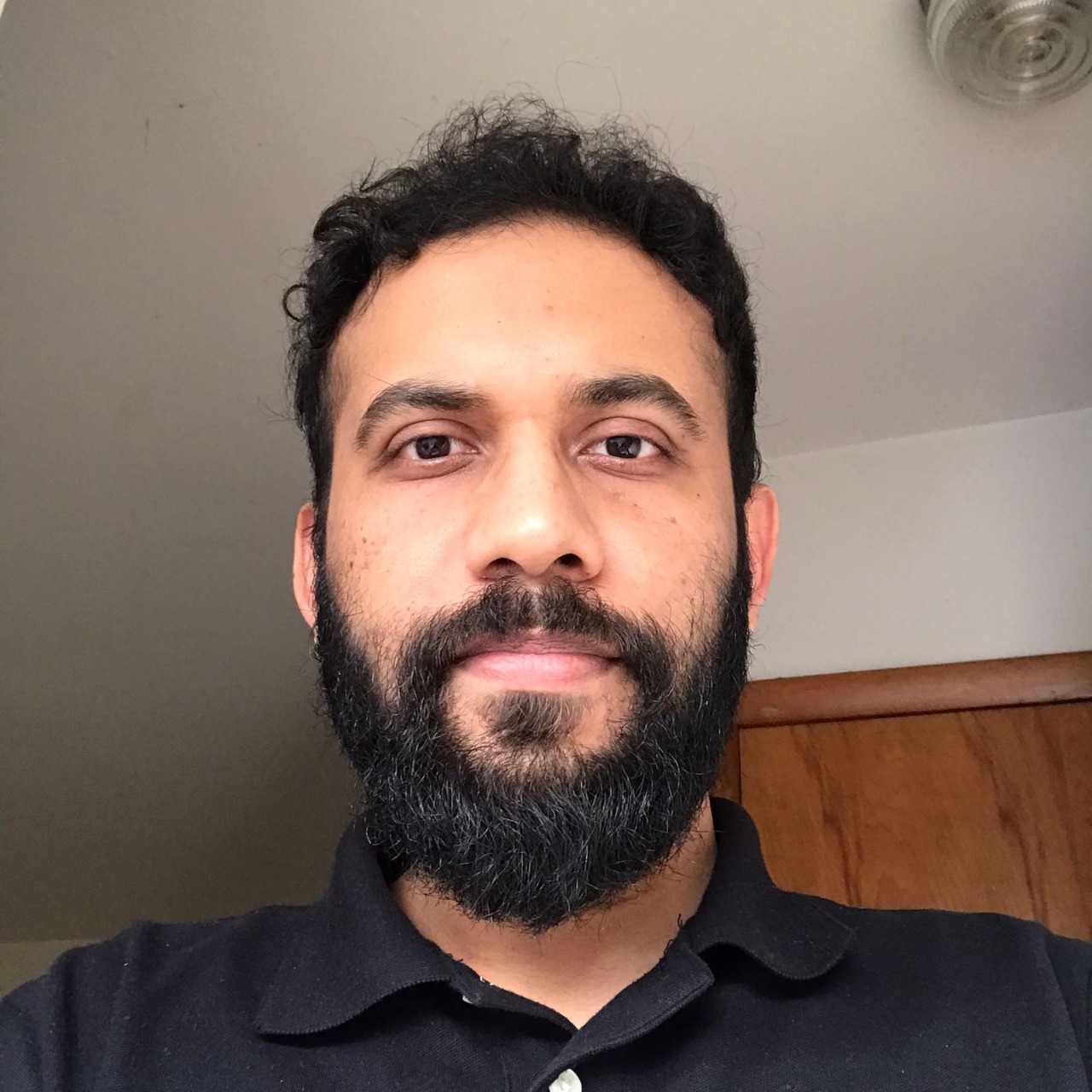}}]
{\textbf{Muhammad Junayed Hasan Zahed}} is a Graduate Research Associate and a Ph.D. candidate in Aerospace Engineering at the University of Arizona. From 2022 to 2024, he served as a Graduate Research Assistant at The Pennsylvania State University. Previously, he was a Senior Faculty member (2020–2021) in the Department of Mechanical Engineering at the University of Creative Technology, Chittagong (UCTC). He holds a B.Sc. in Mechanical Engineering from Bangladesh University of Engineering and Technology (BUET), an M.S. in Mechanical Engineering from the University of Missouri–Kansas City (UMKC), and an M.S. in Aerospace Engineering from The Pennsylvania State University. His research interests span robot learning, multi-agent systems, autonomous robots, control, and algorithm development for robotic systems.

\end{IEEEbiography}

\begin{IEEEbiography}[{\includegraphics[width=1in,height=1.25in,clip,keepaspectratio]{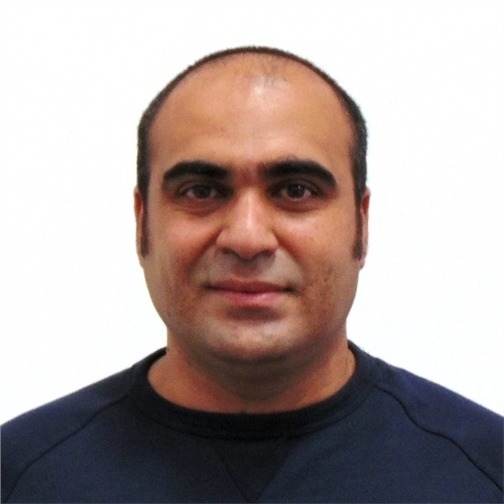}}]
{\textbf{Hossein Rastgoftar}} is an Assistant Professor at the University of Arizona. Prior to this, he was an adjunct Assistant Professor at the University of Michigan from 2020 to 2021. He was also an Assistant Research Scientist (2017 to 2020) and a Postdoctoral Researcher (2015 to 2017) in the Aerospace Engineering Department at the University of Michigan Ann Arbor. He received the B.Sc. degree in mechanical engineering-thermo-fluids from Shiraz University, Shiraz, Iran, the M.S. degrees in mechanical systems and solid mechanics from Shiraz University and the University of Central Florida, Orlando, FL, USA, and the Ph.D. degree in mechanical engineering from Drexel University, Philadelphia, in 2015. 
\end{IEEEbiography}

\vfill

\end{document}